\documentclass{ar-1col-S2O}
\usepackage[numbers]{natbib}
\usepackage{url}
\usepackage{bbold}
\usepackage{bm}
\usepackage{amsmath,mathtools}
\usepackage{graphicx}
\usepackage{mathrsfs}
\usepackage{braket}
\jname{Xxxx. Xxx. Xxx. Xxx.}
\jvol{AA}
\jyear{YYYY}
\doi{10.1146/((please add article doi))}

\begin{document}

\markboth{Nicolas Schunck}{Machine Learning for Nuclear Theory}

\title{Machine Learning for Nuclear Structure and Reaction Theory}

\author{Nicolas Schunck$^1$
\affil{$^1$Nuclear data and Theory Group, Nuclear and Chemical Science Division,
Lawrence Livermore National Laboratory, California, USA 94550;
email: schunck1@llnl.gov}}

\begin{abstract}
Artificial intelligence and machine learning (AI/ML) techniques are
revolutionizing how we conduct scientific research. The goal of this article is
to give a brief overview of the changes that AI/ML techniques have brought about in
the low-energy nuclear theory of atomic nuclei. The introduction of accurate
and efficient emulators of nuclear models over the last fifteen years was
critical to enable the systematic use of Bayesian statistical methods and the
rigorous quantification and propagation of theoretical uncertainties into predictions of
physical observables. As a result, quantified nuclear theory has become the norm
and can more confidently inform experimental programs worldwide. Looking
forward, AI/ML could provide useful methods to integrate the field further,
e.g., by merging nuclear structure and reactions or building integrated
pipelines to produce nuclear data for fundamental science and applications.
\end{abstract}

\maketitle

\tableofcontents




\newcommand{\afaire}[1]{{\textcolor{red}{\sc #1}}}

\newcommand{\gras}[1]{\boldsymbol{#1}}
\newcommand{\prob}{P}
\newcommand{\pdf}{p}
\newcommand{\pr}{{\rm pr}}
\newcommand{\like}{L}
\newcommand{\KL}{{\rm KL}}
\newcommand{\model}{\mathcal{M}}
\newcommand{\modFun}{f}
\newcommand{\emu}{\hat{\mathcal{M}}}
\newcommand{\emuFun}{\hat{f}}
\newcommand{\discr}{\delta}
\newcommand{\feats}{\gras{\nu}}
\newcommand{\inps}{\mathbf{x}}
\newcommand{\inp}{x}
\newcommand{\sizeInp}{N}
\newcommand{\domInp}{\mathbb{X}}
\newcommand{\params}{\gras{\theta}}
\newcommand{\param}{\theta}
\newcommand{\sizePar}{D}
\newcommand{\domPar}{\mathbb{P}}
\newcommand{\hyper}{\gras{\alpha}}
\newcommand{\data}{\mathbf{y}}
\newcommand{\dat}{y}
\newcommand{\domDat}{\mathbb{Y}}
\newcommand{\sizeDat}{K}
\newcommand{\newData}{\mathbf{y}^{*}}
\newcommand{\nSamp}{n}
\newcommand{\cov}{\Sigma}
\newcommand{\outs}{\mathbf{z}}
\newcommand{\out}{z}
\newcommand{\sizeOut}{K}
\newcommand{\domOut}{\mathbb{Y}}
\newcommand{\weights}{W}
\newcommand{\bias}{\mathbf{b}}
\newcommand{\activ}{\hat{h}}
\newcommand{\ancestors}{\mathcal{A}}
\newcommand{\loss}{\mathcal{L}}
\newcommand{\sizeLat}{M}
\newcommand{\latents}{\mathbf{z}}
\newcommand{\latent}{z}
\newcommand{\domLat}{\mathbb{L}}
\newcommand{\pars}{\gras{\phi}}
\newcommand{\Enc}{\mathcal{E}}
\newcommand{\Dec}{\mathcal{D}}
\newcommand{\nEC}{n_{\rm EC}}
\newcommand{\nH}{n_{\rm H}}
\newcommand{\Hker}{\underline{H}}
\newcommand{\Nker}{\underline{N}}
\newcommand{\eigvec}{\underline{\gras{\beta}}}
\newcommand{\eigval}{\underline{E}}
\newcommand{\nsp}{n_{\rm s.p.}}
\newcommand{\nb}{n_{\rm b}}
\newcommand{\nr}{n_{\rm r}}
\newcommand{\spaceOrig}{\mathcal{V}_{N}}
\newcommand{\spaceRed}{\mathcal{V}_{n}}
\newcommand{\sizeOrig}{N}
\newcommand{\sizeRed}{n}

\newcommand{\GP}{\mathcal{GP}}


\section{INTRODUCTION}
\label{sec:intro}

It is a fitting introduction to this article to begin with the definition of
artificial intelligence and machine learning (AI/ML) as given by an AI model itself:
{\it ``Artificial Intelligence is the broad science of building systems that
mimic human intelligence, while Machine Learning is a specific subset of AI
where computers learn patterns from data instead of using hard-coded rules''}.
Few would object to the claim that AI/ML has been changing the world. In
science, it certainly represents a paradigm shift akin to the introduction of
scientific computing, with the crucial difference that the pace of changes is
notably faster than it was with computers. As the field and applications of
AI/ML are expanding so rapidly, having a snapshot of its impact on nuclear
theory can be instructive. Yet, that task itself is daunting, as nuclear
theory is a very broad domain that ranges from the quarks and gluons of quantum
chromodynamics (QCD) to the protons and neutrons of atomic nuclei and extremely
large, macroscopic structures such as neutron stars. Covering the impact of
AI/ML throughout such diverse fields would be presumptuous. It was thus
necessary to scale down the scope of this review further: it is tightly focused
on AI/ML for low-energy nuclear structure and reaction theory, that is, the
theory of atomic nuclei.

Within this purview, this review has three major goals. The first one is to
give a simple and pedagogical introduction to the most common AI/ML techniques
encountered in low-energy nuclear theory, with special emphasis placed on
explaining concepts and elucidating some of the AI/ML vocabulary. The second
goal is to give a comprehensive snapshot of applications of such AI/ML
techniques to the field and highlight what advances they enabled. The third and
final goal is to offer pointed critiques where needed, and highlight possible
opportunities and challenges of this field.

The manuscript is organized in three main sections. Section \ref{sec:emulators}
discusses emulator techniques. In the case of non-intrusive emulators, the
surrogate model is trained to predict directly the output of a theoretical
model; in contrast, intrusive emulators build an altogether different model by
learning a new set of equations. Section \ref{sec:uq} is focused on uncertainty
quantification (UQ) and propagation of theoretical uncertainties that originate
from the phenomenological nature of all nuclear theories. Both calibration and
UQ abundantly make use of emulators. Section \ref{sec:augmented} discusses how
to use AI/ML techniques to ``augment'' existing nuclear theory models, either
by learning the discrepancy between predictions and data, or by combining
predictions from different competing models. Some of the important challenges,
limitations, and possible opportunities of AI/ML in low-energy nuclear theory
are briefly discussed in the conclusion.


\section{EMULATOR TECHNIQUES}
\label{sec:emulators}

Machine learning applications geared toward model emulation involve a few
essential concepts. Model {\em parameters} characterize the model. In the
context of nuclear theory, examples of model parameters include, but are not
limited to, the coupling constants of the nuclear potential or of the energy
functional, the parameters of the nuclear liquid drop, mean field, optical
potential, collective model, etc. Physical {\em inputs} are the ``points'' at
which the model is evaluated, for example the value of the proton number $Z$
and neutron number $N$ (or mass number $A$), energy $E$, angular momentum $J$,
etc. {\em Features} are the inputs to the emulator. They are often chosen among
the physical inputs and quantities derived from them, i.e., the isospin
$I = (N-Z)/A$. It is still useful to distinguish between inputs and features
because in other applications of AI/ML such as discrepancy modeling, features
may be obtained from the physics model {\em outputs}, which are the
quantities one wishes to emulate. In low-energy nuclear theory, these could be
quantum-mechanical observables (energy, decay rate, cross section) or any kind
of theoretical outputs such as densities or wave functions.
{\em Hyperparameters} are the parameters that characterize the emulator itself.
Training of the emulator is nothing more than determining the value of all the
hyperparameters. Finally, the {\em loss} function (or cost function) is the
metric used to define the quality of the emulator.

Unfortunately, there is not even the beginning of a consensus on a common set
of notations for any of these concepts in the literature. This review will
employ the following conventions. For a generic model $\model$, the model
parameters will be noted $\params = (\param_1, \dots, \param_{\sizePar})$ with
$\params\in\domPar^{\sizePar}$ and $\sizePar$ the number of model parameters.
Both physical inputs and features will be noted as $\inps =
(\inp_1,\dots, \inp_{\sizeInp})$ with $\inps\in\domInp^{\sizeInp}$ and
$\sizeInp$ the number of input features. The model outputs will be noted
$\data = (\dat_1,\dots, \dat_{\sizeDat})$ with $\inps\in\domDat^{\sizeDat}$ and
$\sizeDat$ the number of outputs to be simultaneously emulated. Applying the
model $\model$ with parameters $\params$ at locations $\inps$ means
$\data = \modFun(\inps,\params)$.
Model parameters, inputs, and outputs and AI/ML features and hyperparameters
could be either integers, real or complex numbers, hence $\domPar$, $\domInp$,
and $\domDat$ can be any of $\mathbb{N}$, $\mathbb{R}$, $\mathbb{C}$.


\subsection{Non Intrusive Emulators}

As mentioned earlier, non-intrusive means that the emulator is trained to
approximate the output of the physics model directly, not to recast that model
into an alternative set of equations. In low-energy nuclear theory, the main
application of such emulators is thus the prediction of observables (energy,
radii, etc.). A less common variant of non-intrusive emulators is to fit the
degrees of freedom of the model. In quantum mechanics, observables are computed
from the expectation value of some operators on wave functions: emulating the wave
functions would qualify as non-intrusive emulation. Schematically, one may
write
\begin{equation}
\data = \emuFun(\inps,\hyper(\params)) + \gras{\epsilon}
\label{eq:emul}
\end{equation}
where the emulator $\emuFun$ is evaluated at the input points $\inps$ and
depends on hyperparameters $\hyper$ which themselves are functions of the model
parameters $\params$. the rest of this section will focus on the most common emulators -- Gaussian processes
and different flavors of neural networks -- but there exist many other possible
techniques; for a recent overview, see \cite{rumsey2026emulators}.


\subsubsection{Gaussian processes}
\label{subsubsec:gp}

This short overview of the basic concepts of Gaussian processes will be largely
borrowed from the comprehensive introduction textbook of Rasmussen
\cite{rasmussen2006gaussian}. A Gaussian process (GP) is a collection of random
variables, any finite number of which follows a joint normal distribution.
Approximating the function of Equation \ref{eq:emul} by a GP means writing
\begin{equation}
\emuFun(\inps) \sim \GP(m(\inps),k(\inps,\inps'))
\end{equation}
where $m(\inps)$ is the mean function and $k(\inps,\inps')$ the covariance
function. In simple terms, the covariance function captures the amount of
correlation between the function value at two different input locations $\inps$
and $\inps'$. What these inputs $\inps$ represent entirely depends on the
physics case: they could be proton and neutron number, $\inps \equiv (Z,N) \in
\mathbb{N}^2$, a set of multipole moment expectation values, $\inps \equiv
(\braket{\hat{Q}_{20}}, \braket{\hat{Q}_{30}}, \braket{\hat{Q}_{40}}) \in
\mathbb{R}^3$, etc. It could also be the model parameters $\params$ at some
fixed locations, say some low-energy coupling constants
$\params = ( c_{1}, \dots c_{k},\dots)$ for a finite set of nuclei. The GP is said to be
stationary if the covariance function only depends on the distance
$||\inps-\inps'||$. In practice, the GP is trained by parameterizing the mean
and covariance functions with some functional form and associated
hyperparameters $\hyper$, and using a collection of data points
$\{ (\inps_i, \data_i) \}_{i=1,\dots,n}$ to fit these parameters and fully
characterize the GP. For example, the standard squared-exponential covariance
function reads
\begin{equation}
k(\inp_i,\inp_j) = \sigma_{s}^2 \exp\left( -\frac{(\inp_i - \inp_j)^2}{2\ell^2} \right) + \sigma_{n}^2\delta_{ij}
\end{equation}
where the signal variance $\sigma_{s}$, noise variance $\sigma_{n}$, and length
scale $\ell$ are the hyperparameters $\hyper \equiv (\sigma_{s}, \sigma_{n},
\ell)$. The main disadvantage of GPs is that training involves inverting or
Cholesky decomposing a matrix of size $\nSamp$ and thus scales like $\nSamp^3$:
the more samples, or training points, the more expensive training becomes
\cite{rasmussen2006gaussian}.

Gaussian processes have been abundantly used in low-energy nuclear theory for
emulating both observables and model degrees of freedom. One of the first
applications was the construction of an emulator to enable the first Bayesian
calibration of the Skyrme energy functional at the deformed
Hartree-Fock-Bogoliubov (HFB) level \cite{higdon2015bayesian}; see Section
\ref{sec:uq} for a more in-depth discussion of Bayesian calibration and UQ. A comparison
between the direct minimization of the loss function (``frequentist'' approach)
and the Bayesian approach was presented in \cite{schunck2020calibration}. GPs
were also used to directly build emulators of binding energy \cite{yuksel2024nuclear} or
of the energy $E(Z,\rho_b)$ of the inner crust of neutron stars as function of
proton number $Z$ and baryon density $\rho_b$ \cite{pastore2017new}. In both
cases, GPs produced excellent fits to data but poor extrapolations as they are
known to ``revert to the mean'' far away from the training set. GPs were also
used to emulate the value of the mean field and pairing potentials of the HFB
theory on a quadrature grid \cite{verriere2022building}.

All applications of GPs in nuclear theory have only involved stationary GPs
describing scalar data (single-output GP). Even in the case of
\cite{verriere2022building}, where the target functions were the mean-field and
pairing potentials on a linearized grid, that is, a vector function
$\sizeDat >1$, the emulator was constructed by training $\sizeDat$ independent,
stationary, single-output GPs. A straightforward extension of such
single-output GPs is the multi-output GP (MOGP), which aims at using a single
GP to model all the data $\data$ simultaneously \cite{conti2010bayesian}. In
such a case, the covariance matrix must now describe correlations between the
component $\dat_n$ of $\data$ at locations $\inp_i$ and $\inp_j$, between any
pair of components $\dat_m$ and $\dat_n$ at a given location $\inp_i$, and the
correlations between different components at different locations. This
obviously increases the number of hyperparameters, hence the sources of
uncertainties, as well as the computational complexity. The latter could
mitigated by introducing separable forms of the covariance matrix
\cite{bilionis2013multioutput,lin2021multioutput}.

Another possible extension is non-stationary GPs, where the requirement that
the covariance function depends on $||\inps-\inps'||$ is dropped
\cite{noack2024unifying}. Two important practical challenges with
non-stationary GPs are to ensure the positive semi-definiteness of the
covariance matrix $K_{ij} = k(\inp_i,\inp_j)$ and handle potentially large
numbers of parameters. Results from other fields suggest that non-stationary
GPs may give much better estimates of uncertainties \cite{noack2024unifying}.


\subsubsection{Neural networks}
\label{subsubsec:nn}

At the simplest level, an artificial neural network (ANN) is nothing but a
(differentiable) parameterized form for the approximate function $\emuFun$. It
takes some inputs $\inps\in\domInp^{\sizeInp}$ and converts them to some
outputs $\outs\in\domOut^{\sizeOut}$. This section summarizes the techniques that
are most commonly used in nuclear theory; for a more comprehensive review of
deep-learning techniques, the reader is referred to the excellent introduction
by Bishop and Bishop \cite{bishop2023deep}.

\paragraph{Feed-Forward Neural Networks}
For a general feed-forward deep neural network, the parametrized function is
built by composing several elementary operations, where the $k$ component, or
node, of $\outs$ at layer $(\alpha)$ is computed as
\begin{equation}
\out_{k}^{(\alpha)} = \activ^{(\alpha)}\left(
\sum_{j\in\ancestors(\alpha)} \weights_{kj}^{(\alpha)}\out_{j}^{(k-1)} + \bias_{k}^{(\alpha)}
\right)
\label{eq:NNlayer}
\end{equation}
where $\activ^{(\alpha)}$ is called the activation function at layer
$(\alpha)$, $\weights^{(\alpha)}$ is a learnable matrix of weights of size
$\sizeOut \times \sizeInp$ and $\bias^{(\alpha)}\in\domOut$ a vector of
learnable biases. The notation $j\in\ancestors(\alpha)$ denotes all the nodes
$j$ at layer $(\alpha)$ that lead to the output component $k$. Note that if
$j\in[1,\sizeInp]$, then the operation reduces to the standard matrix-vector
product.

\begin{figure}[!htb]
\includegraphics[width=\linewidth]{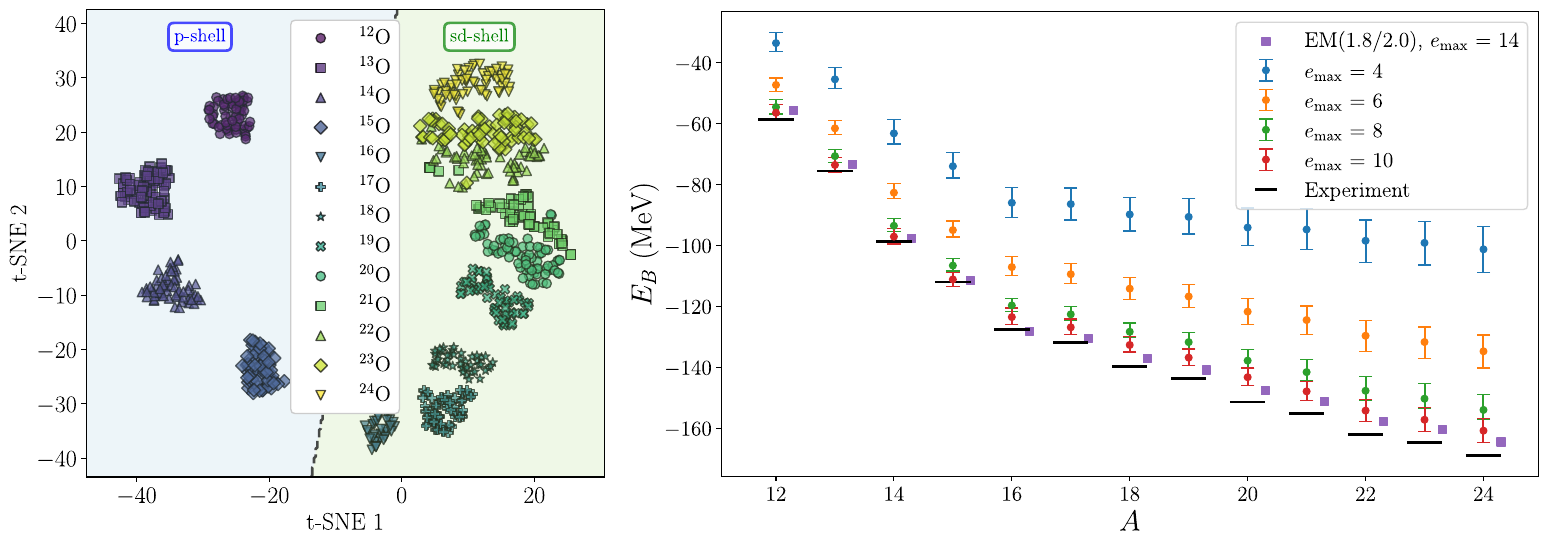}
\caption{Left: Two-dimensional projection of the learned embedding space learned
from calculations of energies and radii for different basis
truncation schemes within the valence-space in-medium similarity
renormalization groups by the hierarchical Bayesian framework BANNANE. Right:
Convergence of BNN emulated values as function of basis space size.
Taken from \cite{belley2026global}.}
\label{fig:bannane}
\end{figure}

Each layer of the type described by Equation \ref{eq:NNlayer} transforms the
original data and can be thought of as generating a new representation of that
data. These learned representations are often called {\em embeddings}, and the
space they span is often called {\em latent space}. To each input corresponds a
point in the latent space. Because of this mapping, clusters of points or
``geometrical'' structures in the latent space could point to some underlying
physics; see left panel of Figure \ref{fig:bannane}.

Training ANNs require determining all the weights $\weights$ and biases $\bias$.
This is typically achieved by minimizing a loss function that quantifies the
difference between the output $\outs$ of the network and the expected data
$\data$ across a given training dataset. The simplest and most common loss
function for regression problems is the mean-square error (MSE) between
predicted outputs and data for $\nSamp$ samples $\loss_{\rm MSE} =
\frac{1}{\nSamp}\sum_{i=1}^{\nSamp} \big( \emuFun(\inps_i,\params) - \data_i \big)^2 $.
One can show that minimizing this function corresponds to maximizing the
likelihood function associated with the model under the assumption of Gaussian
noise \cite{bishop2023deep}. However, there is an infinite number of possible
loss functions; see, e.g., \cite{terven2025comprehensive} for a general review.
In \cite{verriere2022building}, loss functions are briefly discussed in the
context of ``distances'' between quantum many-body states. This aspect seems to
have been largely neglected in low-energy nuclear theory but could be important
to improve the training of ANNs.

There are relatively few direct applications of simple feed-forward neural
networks in nuclear theory. In \cite{lasseri2020taming}, ensembles, also known as committees, of
feed-forward neural networks were used to learn the collective degrees of
freedom of a 5DCH Hamiltonian. Training consisted of various (discretized)
functions of the quadrupole deformation $(\beta,\gamma)$ such as the
HFB energy, inertia tensor, etc. for a subset of the
nuclear chart. The committee of neural networks was then able to predict
with excellent accuracy the values of these functions for other nuclei. A
somewhat similar approach was adopted in \cite{lay2024neural}, where ANNs
learned the potential energy and components of the collective inertia tensor to
accelerate calculations of spontaneous fission half lives.

\paragraph{Bayesian Neural Networks}
Bayesian neural networks (BNN)  are important to understand several concepts.
BNNs assign probability distribution functions to the weights of the ANN
\cite{goan2020bayesian}. As a consequence, training the model means finding the
posterior probability distribution function
\begin{equation}
\pdf(\params|\data) = \frac{\pdf(\data|\params)\pdf(\params)}{\pdf(\data)},
\qquad
\pdf(\data) = \int \pdf(\data|\params)\pdf(\params)d\params
\label{eq:bayes}
\end{equation}
In this expression, $\pdf(\params)$ is the prior distribution of the parameters,
the form of which is driven by the problem one wants to solve. The second term in the
numerator, $\pdf(\data|\params)$, is the likelihood function. It is most
commonly taken as a normal distribution,  $\pdf(\data|\params) =
\mathcal{N}(\emuFun(\inps,\params), \sigma^2)$. The key challenge is to find
the denominator $\pdf(\data)$, the marginal likelihood, also known as model evidence.
In principle, this would require integrating over the entire parameter space.
When the posterior and prior follow the same distribution -- the prior and the
likelihood are called conjugate distributions -- the integral may be computed
analytically. When this is not possible, a common approach is to use
variational inference, where one assumes the form of the posterior distribution
$\pdf$ (e.g., some normal distribution), adopts a parametric approximation for
it $p\approx q_{\gras{\phi}}$, and finds the parameters $\gras{\phi}$ of that
distribution such that (i) the data $\data$ is well approximated by the model
and (ii) the parameters $\params$ follow the prescribed distribution $p$
\cite{blei2017variational}. In practice, this is achieved by maximizing what is
called the Evidence Lower Bound (ELBO), the loss function of which is given
below directly in its most practical form
\begin{equation}
\loss_{\rm ELBO}
= E_{q}[ \ln \pdf(\data|\params) ] - \KL\big[q_{\gras{\phi}}(\params) | \pdf(\params)\big]
\end{equation}
where the notation $E_{q}$ means taking the mean with respect to all
$\gras{\phi}$-parameterized, $q$-distributions, that is,
\begin{equation}
E_{q}[ \ln \pdf(\data|\params) ] = \int \ln \pdf(\data|\params) q_{\gras{\phi}} d\gras{\phi}
\end{equation}
and where $\KL\big[q_{\gras{\phi}}(\params) | \pdf(\params)\big]$ is the
Kullback–Leibler divergence (KL divergence) that quantifies the distance
between the two probability distribution functions $q_{\gras{\phi}}(\params)$
and $\pdf(\params)$.

Bayesian neural networks were mostly used in low-energy nuclear theory to learn
the discrepancy between a baseline model and the actual data of interest. These
ML-augmented nuclear theory applications will be discussed in more details in
Sec.\ref{sec:augmented}. One of the rare examples where BNNs was used to
directly learn theoretical data -- binding energies and charge radii from a
calculation with the Valence Space In-Medium Similarity Renormalization group (VS-IMSRG) -- was in the
BANNANE framework of \cite{belley2026global}, where multiple BNNs were stacked
together to form a hierarchical, multi-fidelity BNN trained on VS-IMSRG of
nuclei at different fidelity; see right panel of Figure \ref{fig:bannane}.
Since the observables vary rather smoothly with respect to both the low-energy
constants of the Hamiltonian and the $e_{\rm max}$ truncation of the VM-IMSRG
calculations, the performance of the framework is excellent.

\paragraph{Autoencoders}
Autoencoders (AE) are a simple example of a feed-forward ANN. Their main
characteristic is that they are designed to reduce the dimensionality of
the data: the size of the latent space is much smaller than the initial space,
that is, information is compressed. Autoencoders can be thought of as a
generalization of the commonly used Principal Component Analysis (PCA), which
is somewhat similar to an AE with a single layer and linear activation functions
trained with a mean-square loss. The encoder $\Enc$ can be paired with a
decoder $\Dec$ that is trained by fitting the same data that was encoded, but the
decoder can also map to a different type of data, in which case the AE serves
as an effective functional operator (it transforms the input into a different
output). For example, one might imagine converting binding energies into decay
half lives. Note that encoders, as operators, work at a fixed resolution, i.e.,
they will not truly map function to function, but quantized function to
quantized function. Therefore, they differ from neural operators
which seek to parameterize this functional mapping \cite{kovachki2023neural}.

Autoencoders were tested in \cite{verriere2022building} to explore the
possibility of building fast emulators of potential energy surfaces. The inputs
$\inps$ were a set of canonical HFB wave functions
for protons and neutrons discretized on a 2D spatial grid. The training set
consisted in a set of HFB configurations in a 2D collective space spanned by
the axial quadrupole and octupole moments. The authors explored different sizes
of the latent space from $\sizeLat = 20$ to 10, showing a decent reconstruction
quality. A similar conclusion was reached in \cite{hizawa2024nonempirical} by
adopting a different strategy. The data was the one-body density $\rho$, also
discretized on a 2D grid, and samples were generated by HFB calculations in
$^{236}$U for a large number of harmonic traps, leveraging the Hohenberg-Kohn
theorem of density functional theory \cite{hohenberg1964inhomogeneous}.

\paragraph{Variational Autoencoders}
One of the most popular applications of the concept of AE is the variational
autoencoder (VAE) \cite{kingma2019introduction}. On a practical level, VAEs can
be thought of as turning AEs into generative models, that is, models that can
build new realizations of data. The idea is not only to encode the observed
data $\data$ into a smaller dimensional space like AEs, but to assume that each
of the latent vectors $\latents$ associated with a given data vector $\data$ is
a sample of a yet-to-be-determined posterior distribution $\pdf(\data,\latents)
= \pdf(\data|\latents)\pdf(\latents) = \pdf(\latents|\data)\pdf(\data)$. This
distribution is obtained through variational Bayesian inference similarly to
the determination of ANN weights for BNNs \cite{blei2017variational}. A trial
probability distribution $q_{\gras{\phi}}(\latents|\data)$ characterized by the
parameters $\gras{\phi}$ is used to approximate the unknown
$\pdf(\latents|\data)$. The optimal distribution $q_{\gras{\phi}}$ is the one
that minimizes the KL divergence between the two distributions based on the
observed data. Like for BNNs, minimizing the KL divergence is equivalent to
maximizing the ELBO which now reads
\begin{equation}
\loss_{\rm ELBO} = E_{q}[ \ln p(\data|\latents) ] - \KL\big[ q_{\gras{\phi}}(\latents) | \pdf(\latents) \big]
\label{eq:loss_VAE}
\end{equation}
This is actually computable if one chooses for the functional form of the prior
a specific distribution in the latent space, $\pdf(\latents)$, e.g.,
a normalized normal distribution. The parametric form
$q_{\gras{\phi}}$ of the variational distribution is actually given by a
ANN -- which is nothing but the encoder part $\Enc$ of the VAE. The first term
on the right-hand side of Equation \ref{eq:loss_VAE} involves
$p(\data|\latents)$ which is the probability of observing $\data$ given some
latent vector $\latents$ (the likelihood function if one regards
$p(\data|\latents)$ as a function of $\latents$): it will be provided by the
decoder part $\Dec$ of the VAE.

VAEs have potential to play an important role in low-energy nuclear theory. For
example, large-amplitude nuclear collective dynamics is often driven by a few
collective variables, most often taken as expectation values of conveniently
chosen operators. Suppose one can encode a set of full many-body wave functions
$\data \equiv \{ \Psi_i \}_{i\in I}$ into a very small-dimensional latent
space: each many-body wave function is effectively mapped into small vectors
$\latents = (\latent_{1}, \dots,\latent_{\sizeLat})$. The encoder is the
function $\Enc_{\gras{\phi}}$ that carries this mapping, $\latents = \Enc_{\gras{\phi}} (\Psi_i)$.
The VAE is then trained by requiring that applying the decoder onto the latent
vector recovers the original many-body wave function:
$\Dec_{\gras{\eta}}(\Enc_{\gras{\phi}}(\Psi_i)) \approx \Psi_i$. The decoder
will depend on learnable parameters $\gras{\eta}$ that are nothing but the
weights and biases of the ANN. Once trained, new realizations $\latents'$ can
be sampled directly from the latent space and converted into new many-body wave
functions.

There are two examples of such applications of VAEs in nuclear theory. In
\cite{lasseri2024generative}, VAEs were used to encode density functional
theory (DFT) solutions in a small continuous collective space. Data samples
were a set of Hartree-Fock calculations in $^{16}$O for different values of the
axial quadrupole moment. The data itself was a set of Slater determinants in
the Thouless parametrization, the dimensionality of which was further reduced
by a Principal Component Analysis (PCA) prior to be input to the VAE. This
dimensionality reduction was necessary to ensure good performance of the VAE as
the number of samples was limited. The same problem of small sample sizes was
faced in \cite{choi2025learning}, where VAE were used to learn simultaneously 4
different types of nuclear cross sections for fast incident neutron energies.
The adopted solution consisted in data augmentation techniques, which increased
the number of available samples.

\paragraph{Mixture Density Networks}
Mixture density networks (MDNN) are another application of ANNs, where the data
itself, and the output of the physics model that describes it, is not simply a
deterministic function of some parameters, but follows an unknown probability
distribution function. This is a clear difference from all applications of ANNs
discussed so far: in Bayesian neural networks, the weights of the network
(= the emulator function $\emuFun$) follow a probability distribution while in
VAEs, it is the vectors of the latent spaces. But in both cases, the output of
the initial model is a deterministic function of its parameters. For MDNNs, the
output is taken as a sum of normal distributions, hence
\begin{equation}
\data \sim \sum_{m=1}^{m} \alpha_i(\inps) \mathcal{N}(\mu_i(\inps), \sigma_i(\inps))
\end{equation}
Training the network implies finding all the parameters $\alpha_i$, $\mu_i$ and
$\sigma_i$ that fully characterize the probability distribution and using each
observation pair $(\inps, \data)$ as samples. This type of architecture was
first tested in \cite{lovell2020quantifying,daningburg2024novel} to emulate
pre-neutron fission fragment mass distributions, which are probabilistic in nature. More
interestingly, it was also used \cite{lovell2022nuclear} to directly learn the
nuclear mass excess $\delta M(Z,N)$ of a nucleus by considering explicitly
experimental uncertainties associated with the measurements and treating the
measured value as the mean of a normal distribution. This approach was later
refined in \cite{mumpower2022physically} by incorporating more
physically-informed features in the network, with a dedicated loss function to
enforce specific constraints on masses.

\paragraph{Discussion}
While feed-forward neural networks form the backbone of many applications of
deep learning to nuclear theory, how they are used depends on the application.
By itself feed-forward ANNs are fully deterministic. However, by choosing to
treat the weights and biases that characterize the ANN as fundamentally
unknowable quantities that are best described by random variables following
some probability distribution conditioned on experimental data, the ML model
becomes probabilistic: this is the case of Bayesian neural networks. The
probabilistic nature of VAEs is different. Here, it is not the weights and
biases of the encoder or decoder that are viewed as random variables, but the
output of the encoder itself, since $\latent \approx \Dec(\data)$ is treated as
a sample of some probability distribution. Both BNNs and VAEs can be thought of
as ``probabilistic'' emulators of a deterministic model which, given some inputs
$\inps$ produces always the same output $\modFun(\inps)$. This stands in contrast to
Mixture Density Networks, where the
model that underpin the data is itself assumed to be probabilistic in nature:
given the same input $\inps$, running the model several times will produce a
distribution of results. This is, for example, the case of Hauser-Feshbach
models of statistical reactions, which involve sampling to produce their
output.

Most attempts of using ML models to learn nuclear masses have adopted a
training/testing split that is uninformative to truly test the predictive power
of the model. Typical examples include training on the Atomic Mass Evaluation
of a given year, say 2016, and using as test sets the new data included in
AME 2020. Another common example involves randomly splitting the AME dataset
in training/testing: most of the time, every testing point is thus adjacent to
several training points, which does not tell much about the ability of the
ML model to extrapolate. A more robust approach was chosen in
\cite{navarroperez2022controlling}, where one of the test sets was all nuclei
heavier than $Z=80$. Similarly, the test set in \cite{lovell2022nuclear} was
made of all nuclei predicted by the FRLDM model of \cite{moller2016nuclear}:
while this choice did not allow to quantify the absolute accuracy of the ML
model (since FRLDM masses may not be the right ones), it guaranteed that the ML
model predictions would not diverge far away from training.

Another important aspect of building robust and reliable ANNs, and AI/ML models
in general, is the number and quality of the features. As discussed in the
context of discrepancy learning in \cite{navarroperez2022controlling}, features
such as $Z$ and $N$ are not always very reliable because almost by definition,
the AI/ML model will be applied for nuclei that may correspond to $Z$ and $N$
values that are far from the values used in training. More complex features
involving distance to the nearest shell closure, odd-even nature of the nucleus,
etc., provide additional, physics-informed features. Yet, they might also lead
to uncontrolled biases. For example, features relying on shell closure may not
extrapolate to superheavy nuclei or near dripline nuclei, where actual magic
numbers may be different from the traditional ones. Conversely, one may think
that features based on, e.g., Coulomb scaling law should be more robust.

To close this discussion, let us also mention that the very process of training
a neural network, which often involves minimizing a function of many parameters,
can create uncertainties. This problem was first identified in the context of
training a ANN to learn nuclear masses \cite{pastore2021extrapolating}. The
authors used epoch averaging to generate multiple realizations of the same ANN
to estimate error bars in the ANN predictions themselves. Alternative methods
to achieve the same goal were proposed in \cite{huang2025quantifying}. This
topic will be discussed further in Section \ref{subsec:systematic} that
pertains to model uncertainties.


\subsubsection{Neural quantum states}
\label{subsubsec:nqs}

Neural quantum states (NQS) are probably one of the most useful applications of
ANNs in quantum many-body physics; see \cite{lange2024architectures} for a
review. In nuclear physics, it has been used mostly in variational quantum
Monte-Carlo (VMC) methods. Recall that this framework seeks to optimize a trial
many-body wave function $\ket{\Psi_{T}} = \mathcal{F} \ket{\Phi}$, where
$\ket{\Phi}$ may take the form of a small linear combination of Slater
determinants of single-particle orbitals or BCS-like pairs, and $\mathcal{F}$
is the Jastrow correlator \cite{carlson2015quantum}. In the initial application
of NQS to VMC calculations, $\ket{\Phi}$ was restricted to a single Slater
determinant \cite{adams2021variational,gnech2021nuclei}. Noting
$R\equiv(\gras{r}_1,\dots\gras{r}_A)$ the coordinates of the $A$ nucleons and
$S = (\gras{s}_1,\dots, \gras{s}_A)$ with $\gras{s}_k = \{ s^z_k, t^z_k\}$ the
$z$ projection of the spin-isospin degrees of freedom, the Jastrow correlator
was expressed as $\mathcal{F} = e^{\mathcal{U}(R)} \tanh\big[ \mathcal{V}(R,S) ]$.
Both functions $\mathcal{U}$ and $\mathcal{V}$ were parametrized by trainable,
permutation-invariant ANNs. The Deep Set architecture of ANNs ensures such
invariance \cite{zaheer2017deep}. These initial studies showed the potential of
NQS to build a many-body correlator with a computational cost that scales
polynomially with the number of particles.

Further refinements of the method aimed at solving the incorrect nodal surface
(the set of coordinates where $\ket{\Psi_{T}}$ should vanish because of the
Pauli principle) caused by the simplified form of $\ket{\Phi}$ adopted in NQS.
One approach to do so consists in extending the Hilbert space by adding
``hidden fermions'' \cite{robledomoreno2022fermionic}. The full correlated wave
function is now written
\begin{equation}
\ket{\Psi_{T}} = \det \left(
\begin{array}{cc}
\phi_v(R, S) & \phi_v(R_h,S_h) \\
\chi_h(R, S) & \chi_h(R_h,S_h) \\
\end{array}
\right)
\end{equation}
where $\phi_v$ is the $A\times A$ matrix representing the visible (=physical)
Fermions single-particle wave functions, taken either at the coordinates of the
visible fermions $(R,S)$ or at the ones of hidden fermions $(R_h,S_h)$. The
latter are expressed as a function of the visible ones, $(R_h,S_h)=f(R_v,S_v)$.
Similarly, $\chi_h$ is the $A_h\times A_h$ matrix representing the $A_h$ hidden
fermions introduced in the theory. The limit $A_h=1$, $\phi_v(R_h,S_h)=0$ and
$\chi_h(R, S)=0$ reproduces the Jastrow-Slater form of the correlated wave
function. In practice, the individual wave functions for both visible and hidden
fermions are directly parametrized by permutation-invariant ANNs
\cite{robledomoreno2022fermionic}. The hidden-nucleon approach was successfully
applied in VMC calculations of $^{16}$O \cite{lovato2022hiddennucleons}.

\begin{figure}[!htb]
\includegraphics[width=\linewidth]{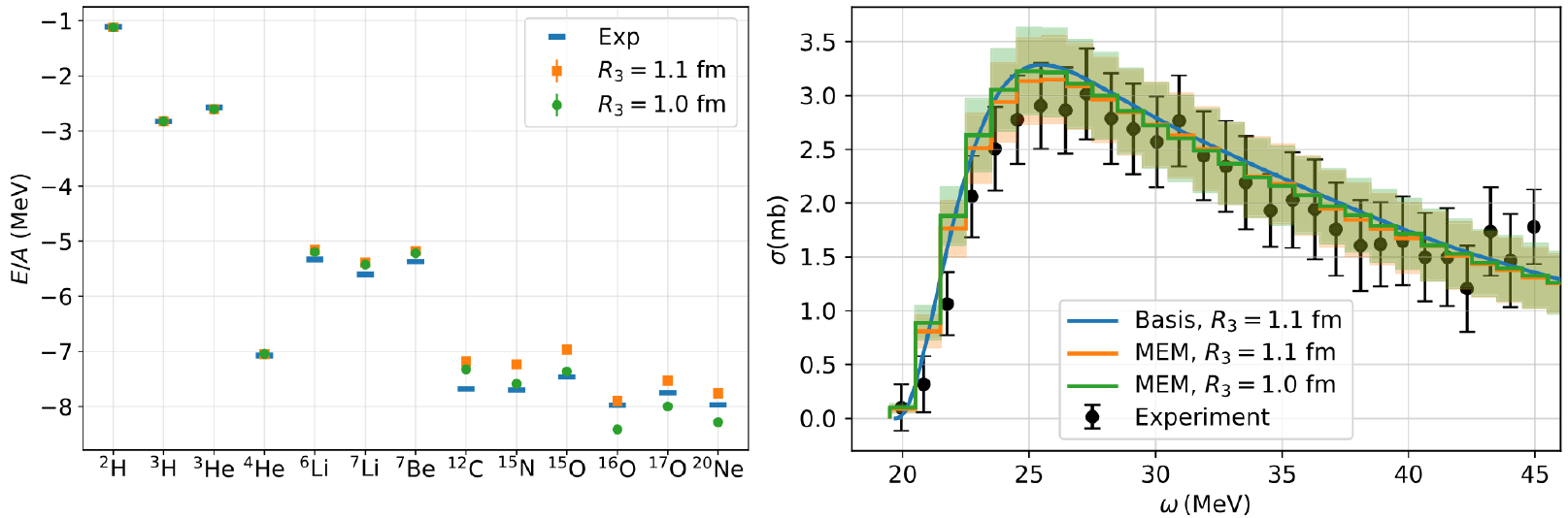}
\caption{Left: Nuclear binding energy per nucleon for selected nuclei with
$A\leq 20$ obtained with neural quantum states for a pionless EFT Hamiltonian;
taken from \cite{gnech2024distilling}. Right: Photoabsorption cross section of
$^{4}$He as a function of photon energy obtained from NQS emulations of the
Lorentz Integral Transform; taken from \cite{parnes2026nuclear}.}
\label{fig:nqs}
\end{figure}

Another method to solve the incorrect nodal surface of single Slater
determinant forms is the neural-network, many-body backflow transformation
\cite{pfau2020initio}. Instead of using hidden particles, the neural-network
backflow transformation extends the variational space by substituting the
coordinates $\gras{r}_k$ of the single-particle wave function of orbital $k$ by
a linear transformation involving all other coordinates
$\{ \gras{r}_i \}_{i\neq k}$, which is itself parameterized by a ANN,
\begin{equation}
\phi_{\mu}(\gras{r}_k,\gras{s}_k) \rightarrow \phi_{\mu} \left( F(\gras{r}_k,\gras{s}_k) + \sum_{j\neq i} G(\gras{r}_{ij}, \gras{s}_i,\gras{s}_j) \right)
\end{equation}
where $\gras{r}_{ij} = \gras{r}_i - \gras{r}_j$ and $F$ and $G$ are trainable
ANNs. The application of this technique to VMC calculations of ground-state
energies with pionless effective field theory (EFT) Hamiltonian (including
spin-orbit and tensor terms) demonstrated superior convergence over the
hidden-fermion approach \cite{yang2023deepneuralnetwork}. The backflow
technique was in fact later combined with the hidden-fermion method to compute
the energy of infinite neutron matter at the low densities characteristics of
stellar inter crust \cite{fore2023dilute} and to perform ground-state
calculations for nuclei up to $A=20$ with pionless EFT Hamiltonians with 2N and
3N forces \cite{gnech2024distilling} as show in the left panel of Figure \ref{fig:nqs}.
NQS were also used to compute nuclear
response functions \cite{parnes2026nuclear}; see right panel of Figure \ref{fig:nqs}.

\subsection{Intrusive Emulators}
\label{subsec:intrusive}

Intrusive emulators aim at learning not just the outputs of a model but a new
set of equations that capture the same physics. A common feature of all such
approaches is to leverage specific mathematical properties of the problem to
solve. The main intrusive emulator techniques employed in low-energy nuclear
theory are eigenvector continuation (EC), reduced basis methods (RBM) and
parametrix matrix models (PMM). As pointed out in \cite{melendez2022model}, EC
are but a special case of RBM and belong to the broader family of reduced order
models (ROM). Similarly, Garlerkin projection methods typical of ROM can be
viewed as a special case of PMMs \cite{jammooadanny2025novel,
cook2026parametric}. These emulators are nearly always employed to accelerate
the calibration of models and enable uncertainty quantification.

\begin{figure}[!htb]
\includegraphics[width=\linewidth]{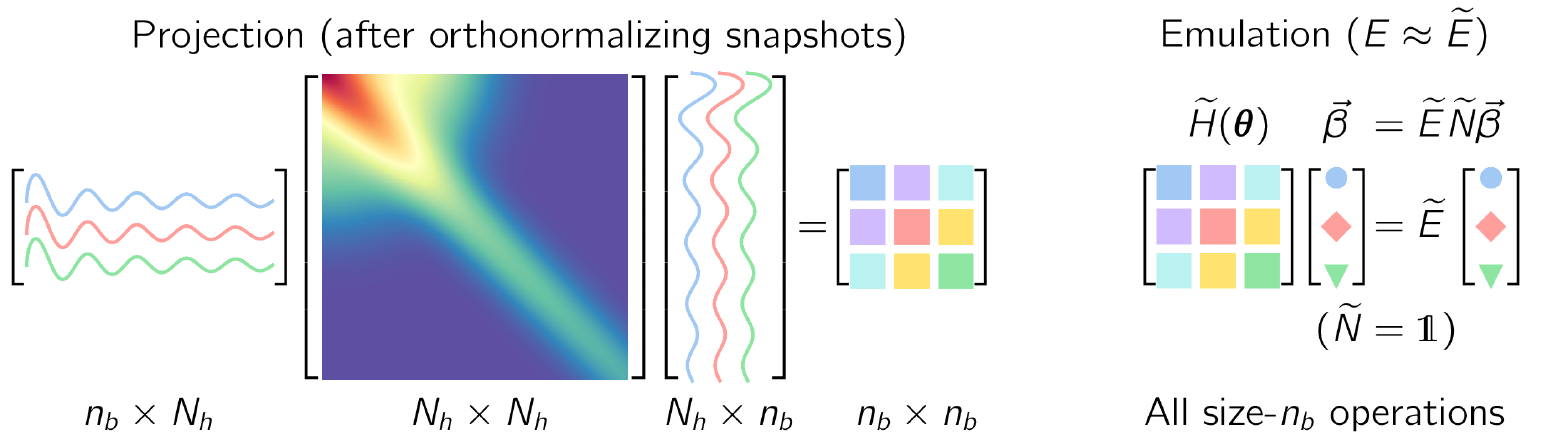}
\caption{Schematic workflow of intrusive emulators based on reduced order
models such as eigenvector continuation and reduced basis methods. The
low-dimensional operator is obtained from a small set of snapshots from the
initial, high-dimensional model. In parametric models, the $\nb\times\nb$
matrix is parametrized directly.
Slightly adapted from \cite{duguet2024colloquium}.}
\label{fig:rom}
\end{figure}

The overall guiding principle, summarized in Figure \ref{fig:rom},
is to map some equation(s) in a high-dimensional
space $\spaceOrig$ into another equation in a lower-dimensional space
$\spaceRed$. The key assumption for these methods to work is that said
equations depend parametrically on some $\params$. The parameters $\params$
would typically be the coupling constants of the nuclear potential or
pseudopotential.


\subsubsection{Eigenvector continuation}
\label{subsubsec:ec}

Eigenvector continuation was introduced in \cite{frame2018eigenvector} to find
the (few lowest) eigenvalues and eigenvectors of a computationally expensive
Hamiltonian $\hat{H}(\params)$ for arbitrary values of some control parameters
$\params$. The method was reviewed extensively in \cite{duguet2024colloquium}.
To quote this paper: {\it ``The key concept is that the eigenvector
$\psi(\params)$ is an analytic function for real values of the parameters
$\params$ and approximately lies on a linear subspace with a finite number of
dimensions.''} Assuming that one seeks to emulate the ground-state solution of
the Hamiltonian, a basis of that linear subspace will be generated by introducing
$\sizeRed$ snapshots of the lowest eigenvector of the Hamiltonian at
parameters values $\params_i$, $\{ \psi^{(i)} \}_{i=1,\dots,\sizeRed}$ with
$\psi^{(i)} \equiv \psi(\params_i)$ and $\hat{H}\psi^{(i)} = E_{0}^{(i)}
\psi^{(i)}$ together with $E_{0}^{(i)} < E_{1}^{(i)} <\dots$. Each
of the snapshot eigenvectors is a column vector of length $\sizeOrig$ in terms
of some convenient basis of the many-body Hilbert space, with
$\sizeOrig \gg \sizeRed$.

These $\sizeRed$ eigenvectors are used to form the $\sizeRed \times \sizeRed$
Hamiltonian kernel
$\Hker_{ij} = \braket{\psi^{(i)}|\hat{H}(\tilde{\params})|\psi^{(j)}}$ and norm
kernel (or Gram matrix) $\Nker = \braket{\psi^{(i)}|\psi^{(j)}}$, where
$\hat{H}(\tilde{\params})$ is the Hamiltonian for the target value
$\tilde{\params}$ of the parameter one is interested in. This step ``only''
requires a few matrix-matrix multiplications. If the dependence of the
Hamiltonian is affine with respect to the control parameters, that is,
$\hat{H}(\params) = \sum_{k} h_k(\params)\hat{H}_{k}$, the contribution of
each operator $\hat{H}_k$ to the Hamiltonian kernel is independent of
$\params$. For a given set of snapshots, these contributions can be computed
once and for all before being folded in with the functions $h_k(\params)$ for
as many values as needed.
Solving the generalized eigenvalue problem, that is, finding the vectors
$\eigvec(\tilde{\params})$ such that
$\Hker(\params)\eigvec(\params) = \eigval(\params)\Nker(\params)\eigvec(\params)$
is computationally inexpensive since all kernels are $\sizeRed \times \sizeRed$
matrices. The generalized eigenvectors $\eigvec$ are expressed in the basis of
the snapshots: they can be converted back to the original basis of the
many-body Hilbert space for practical calculations of actual observables.

Eigenvector continuation proved very successful to obtain rapidly converging
many-body perturbation theory summations for nuclear ground-state calculations
\cite{demol2020improved}. One of the earlier key results of EC was to quantify
uncertainties of coupled-cluster calculations of the binding energy and charge
radius of $^{16}$O as a function of the parameters of the coupling constants of
chiral EFT nuclear potentials \cite{ekstrom2019global}. The method was also
applied to emulate the solutions of the spherical Hartree-Fock Hamiltonian,
again as a function of the coupling constants of chiral potentials, used as
reference states for coupled-cluster calculations \cite{sun2025multiscale}.
Extensions of the method included predicting resonances based on snapshots with
discrete states \cite{yapa2023eigenvector} or obtaining effective emulators of
the exact partial-wave $K$ matrix for two-body scattering reactions by taking
snapshots of scattering wave functions \cite{furnstahl2020efficient}. The
latter framework was further extended with realistic, complex-valued optical
model potentials \cite{drischler2021emulating}. This scheme was later
reformulated by replacing the scattering wave functions snapshots by scattering
$K$-matrix snapshots, that is, the eigenvector continuation method was used to
build an emulator of the Lippmann-Schwinger equation itself
\cite{melendez2021fast}.


\subsubsection{Reduced order models}
\label{subsubsec:rom}

As pointed out in \cite{melendez2022model}, eigenvector continuation is one
among several of model order reduction techniques, which aim at constructing
what are called reduced order models (ROM). In general, such techniques rely on
projecting an equation in a high-dimensional space $\spaceOrig$ into a much
smaller dimensional subspace $\spaceRed$. What mostly changes is the
mathematical methods that implement this projection.

For conciseness, let us discuss ROMs for the generic problem of finding the
solution $\bf{x}\in\spaceOrig$  of the equation $\hat{A}\bf{x} = \bf{b}$ with
$\hat{A}:\spaceOrig\mapsto\spaceOrig$ a linear operator and
${\bf b}\in\spaceOrig$ some vector. For the sake of simplicity, assume that the
space $\spaceOrig$ is a Hilbert space, hence equipped with an inner product,
and that the operatorial equation has been discretized, i.e., the vectors
$\bf{x}$ and $\bf{b}$ can be represented on a given basis, or on some spatial
grid, as a set of $\sizeOrig$ complex numbers, that is,
${\bf x} = (x_1, \dots, x_\sizeOrig)^{T}$. Such cases are very relevant for
low-energy nuclear theory since eigenvalue problems and partial differential
equations (PDEs) can always be put in such a form. Generalizations are
discussed in specialized textbooks; see, e.g., \cite{brenner2007mathematical}.

The most common projection technique is the Galerkin method
\cite{brenner2007mathematical, rabczuk2023machine}. For a family of
$\sizeRed\ll \sizeOrig$ snapshots of vectors ${\bf u}_i\in\spaceOrig$, write
the following approximation of $\bf{x}$
\begin{equation}
\tilde{\bf x} = \sum_{i=1}^{\sizeRed} c_{i} {\bf u}_i
\label{eq:xtilde}
\end{equation}
with the condition that the residual vector ${\bf b} - A\tilde{\bf{x}}$ is
orthogonal to all vectors ${\bf u}_i$. This leads to a system of equations one
can solve for the coefficients $c_i$, which can be put in the reduced form
\begin{equation}
\underline{A}\, \underline{{\bf x}} = \underline{{\bf b}},
\quad\underline{A} = P^\dagger A P,
\quad\underline{\bf x} = P{\bf x},
\quad\underline{\bf b} = P{\bf b}
\label{eq:rom}
\end{equation}
where $P$ the $(\sizeOrig\times \sizeRed)$ matrix formed by stacking together
all the ${\bf u}_i$ vectors. All underlined quantities are either vectors of
dimensions $(\sizeRed\times 1)$ or matrices $(\sizeRed\times \sizeRed)$.
Solving for $\underline{\bf x}$ gives the coefficients $c_{i}$ of the expansion
of Equation \ref{eq:xtilde}. The main challenge is to find the optimum set of
vectors ${\bf u}_i$. In the theory of finite elements for PDEs, this basis is
often chosen beforehand \cite{brenner2007mathematical}.

A more complex yet potentially more useful application of the method is the case
where the linear operator $\hat{A}$ depends parameterically on some parameters
$\params$, $\hat{A} \equiv \hat{A}(\params)$. The challenge in this case in not
so much to solve the general equation $A(\params){\bf x}(\params) =
{\bf b}(\params)$, but to do it many times: the snapshots are associated with
the full solutions at different parameter values $\params_i$, that is,
${\bf u}_i \equiv {\bf x}(\params_i)$. The actual projector $P$ is typically
obtained from the Proper Orthogonal Decomposition (POD) method, where one
computes the singular value decomposition (SVD) of the matrix
$X = ({\bf x}_1^T, \dots {\bf x}_m^T)$ of $m\ll \sizeOrig$ snapshots, and
retains the matrix formed by the $\sizeRed\leq m$ vectors with the highest SVD
value.

Reduced basis methods were implemented for the independent-particle model, both
in its phenomenological version in \cite{anderson2022applications} and its
self-consistent version within nuclear density functional theory in
\cite{bonilla2022training,giuliani2023bayes}. An initial set of $m$ snapshots,
that is, $\nsp$ single-particle wave functions expanded on a basis (or
evaluated on a grid) of $\nb$ points are cast in the form of a matrix of size
$\nb \times n_{\params}$. Retaining the $\sizeRed$ largest diagonal elements of
the singular value decomposition (SVD) of this matrix yields a set of $\sizeRed$
functions: these form the reduced basis, which is potentially different for
each single-particle eigenfunction. Recently, RBMs were also used to emulate
linear response theory, by using as model parameter the complex frequency
$\omega$ of the response, and were shown to outperform the Arnoldi iterative
method \cite{hinohara2026reduced}.

RBMs were also applied to scattering problems, both single-channel scattering
\cite{odell2024rose} and coupled-channel (CC) scattering
\cite{catacora-rios2026wavefunctionbased}. In the case of scattering, the
parameters $\params$ are the parameters of the optical model but also, at least
for neutrons, the energy of the scattering particle. In the particular case of CC
equations, there must be different sets of snapshots for each channel and
$J^\pi$ coupled blocks. If $\{ {\bf u}_i \}_{i=1,\dots,\sizeRed}$ and
$\{ {\bf v}_j \}_{j=1,\dots,m}$ are two sets of snapshots, the projection of
the CC equation, that is, the operation $A \rightarrow \underline{A} =
P^{\dagger} A$ formally, leads to cross terms of the kind
${\bf u}_{i}A{\bf j}^{T}$. As a consequence, the method employed in
\cite{catacora-rios2026wavefunctionbased} is the Petrov-Galerkin RBM. This
approach was recently extended to handle coupled-channels scattering for
deformed nuclei \cite{catacorarios2026emulation}.


\subsubsection{Parametric matrix models}
\label{subsubsec:pmm}

Parametric matrix models (PMMs) are an extension of Galerkin projection methods
\cite{cook2025parametric}. Just like reduced order models, a PMM is a set of
equations to solve in a reduced space, which mostly take the form of some
matrix equations that emulate the true equations of the system of interest.
However, instead of specifying explicitly the reduced space by considering
either $\sizeOrig$ eigenvectors (EC) or $\sizeOrig$ principle components of
some matrix (RBM) as snapshots to build the reduced matrix, the PMM directly
parameterizes this matrix form and finds the unknown parameters by standard ML
training. In other words, the matrix $\underline{A}$ of Equation \ref{eq:rom}
or the Hamiltonian kernels $\Hker$ of the EC method are not {\em computed} but
{\em parameterized}.

\begin{figure}[!htb]
\includegraphics[width=\linewidth]{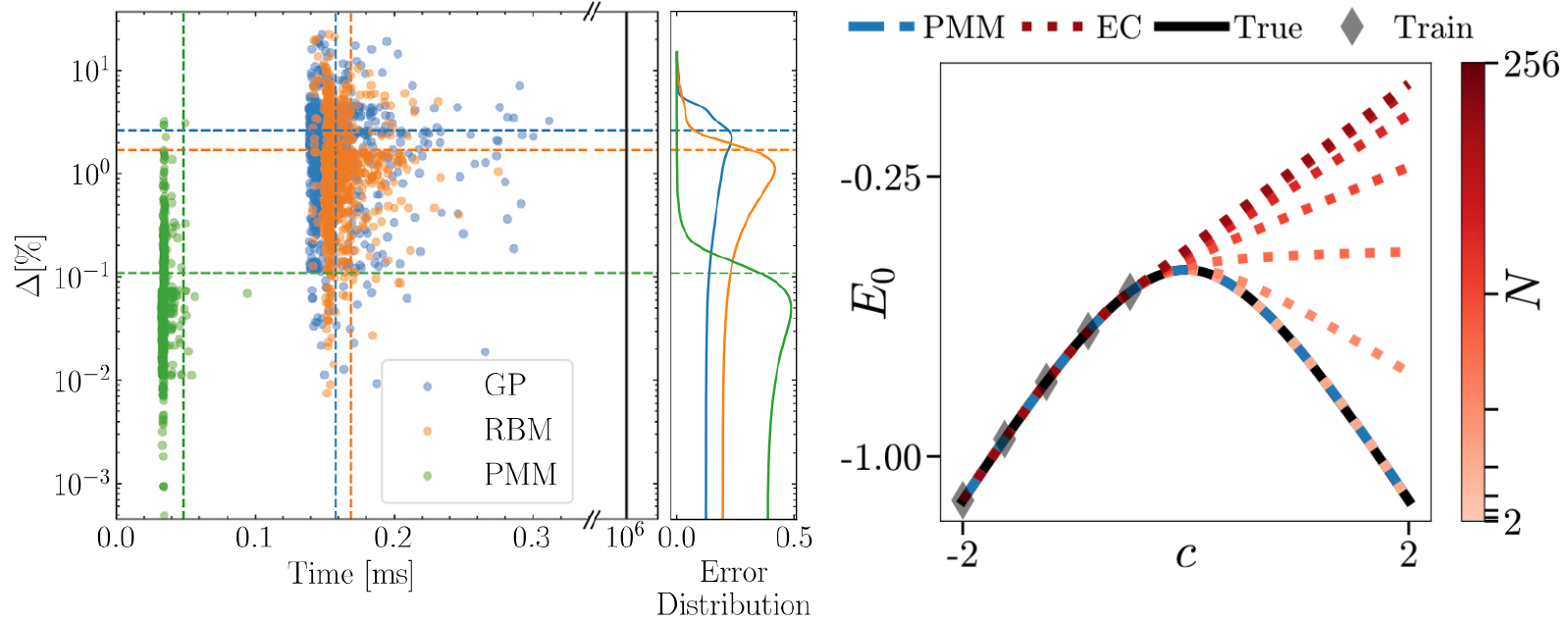}
\caption{Left: Computational accuracy versus time plot of PMMs, RBMs and GPs
emulators for the binding energy of the deuteron within AFDMC;
taken from \cite{somasundaram2025emulators}.
Right: Compared performance of PMMs and ECs on the prediction of the
ground-state energy $E_0$ of a system of $N$ non-interacting spins;
taken from \cite{cook2025parametric}.}
\label{fig:pmm}
\end{figure}

For this seemingly very general formulation to work, constraints must be placed
on the matrices of the PMM. In the original problem of emulating the lowest
eigenvalue of the nuclear Hamiltonian $\hat{H}(\params)$ as function of the
low-energy coupling constants $\params$ of chiral EFT, $\hat{H}(\params) =
\sum_{k} h_{k}(\params)\hat{H}_k$ and the matrices $\hat{H}_k$ have to be
Hermitian. These constraints must be applied to the matrices $\underline{H}_k$
of the PMM \cite{cook2026parametric}. One of the first physics applications of
PMMs was to emulate the Auxiliary-Field Diffusion Monte Carlo (AFDMC) theory. When
compared with non-intrusive GPs or RBMs, PMMs showed superior precision both in
terms of precision and computing time to compute deuteron properties
\cite{somasundaram2025emulators}; see left panel of Figure \ref{fig:pmm}. PMMs
have also exhibited superior performance in their ability to predict model
outputs with only very few training points. The right panel of Figure
\ref{fig:pmm} shows that with only 5 training points, very small $2\times2$
PMMs can reproduce the ground-state energy of $N$ non-interacting spin 1/2
particles. The scalability of PMMs enabled to perform
complete uncertainty quantification and propagation of the low-energy coupling
constants to the neutron equation of state (EoS) of pure neutron matter
\cite{armstrong2025emulators}. A similar UQ study of the EoS of both pure
neutron and symmetric nuclear matter was recently performed within IMSRG
theory \cite{cook2026pmmimsrg}. PMMs have also been applied in DFT to emulate
the calculation of strength functions as a function of DFT model parameters
\cite{jin2025surrogate}.


\section{UNCERTAINTY QUANTIFICATION AND PROPAGATION}
\label{sec:uq}

All nuclear theories are approximations for the solution of the nuclear
many-body problem, and most of them also rely on a hierarchy of
approximations: chiral EFT involves the expansion over momentum-square
\cite{machleidt2016chiral}; many-body methods such as many-body perturbation
theory \cite{tichai2020manybody}, coupled-cluster
\cite{hagen2014coupledcluster}, in-medium similarity renormalization group
\cite{hergert2016inmedium} have well-defined truncation schemes; nuclear DFT
models can be implemented at various levels of fidelity (single-reference,
multi-reference) \cite{schunck2019energy}. Approximations in models of nuclear
structure propagate to the description of their reactions, where they impact
each of the main types of reactions (direct, compound, pre-equilibrium)
\cite{thompson2009nuclear}. All these approximations induce
uncertainties in model predictions. In addition, for a given class of theories
and within a given truncation or approximation level, nuclear models also rely
on unknown parameters that must be calibrated on experimental data. The choice
of the dataset and the calibration procedure add another source of
uncertainties that couple with the systematic ones originating from the
formulation of the theory itself.

Machine learning methods provide powerful tools to address the latter class of
uncertainties by treating model parameters as random variables that obey a
joint probability distribution (the ``posterior'' distribution). Over the past
decade, Bayesian inference techniques have been systematically applied to
determine such posterior distributions for a large class of theoretical models.
In rare cases, it has also been possible to deploy ML methods to target the
first class of uncertainties.


\subsection{Calibration of model parameters}
\label{subsec:fit}

One of the earliest attempts to employ standard statistical methods to quantify
uncertainties from model parameters was in DFT with Skyrme energy functionals,
where a simple singular-value decomposition (SVD) showed early evidence of
ill-constrained parameters \cite{bertsch2005fitting}. The first systematic use
of rigorous statistical methods to fit the Skyrme energy functional at the
deformed HFB level, estimate covariance between parameters and compute the
sensitivity matrix can be traced back to the UNEDF functionals
\cite{kortelainen2010nuclear,kortelainen2012nuclear,kortelainen2014nuclear}.
At the time, the main novelty was the definition of a computationally expensive
loss function (also called objective function) of the generic type
\begin{equation}
\chi^2(\params) = \frac{1}{n_d - n_x}\sum_{t=1}^{T}\sum_{i,j=1}^{\nSamp} (\modFun(\inp_{ti},\params)-\dat_{ti})\cov^{(t)}_{ij} (\modFun(\inp_{tj},\params)-\dat_{tj})
\label{eq:chi2}
\end{equation}
and the use of derivative-free optimization techniques to minimize this
objective function in a computationally efficient way
\cite{wild2015derivativefree}. Note that in all practical applications, the
covariance matrix was assumed to be diagonal $\Sigma^{(t)}_{ij} =
\delta_{ij}\sigma^{(t)}_i$. Under the UNEDF project
\cite{bogner2013computational}, the exact same techniques were also applied to
fit the NN potential of chiral EFT, which resulted in the NNLO${\rm opt}$
parametrization \cite{ekstrom2013optimized}. By adopting the
Levenberg-Marquardt and Newton’s method of minimization thanks to the
implementation of automatic differentiation (AD) in nuclear solvers, the same
team could provide a complete set of uncertainty-quantified chiral EFT
Hamiltonians up to next-to-next-to-leading order in perturbation \cite{carlsson2016uncertainty}.
Derivative-based
algorithms were also employed in parallel efforts to build a relativistic
energy functional relevant for neutron star physics, but derivatives were
estimated with finite differences \cite{chen2014building}.

Direct minimization of a suitable objective function provides an optimal set
of model parameters and covariance information can additionally inform on the
local structure near the minimum. However, the topology of the parameter space
for models with many parameters, especially non-linear models such as DFT with
density-dependent effective Hamiltonians, can be very complex. Bayesian
calibration potentially reconstructs the full posterior, multi-dimensional
distribution. It was first identified as a promising tool for low-energy
nuclear theory in the context of chiral EFT parameters
\cite{schindler2009bayesian}.

In the Bayesian approach, the parameters $\params$ of the model are treated as
genuine random variables that follow some unknown probability distribution
function. The goal of Bayesian calibration is to determine this distribution
based on, or conditioned on, some experimental data. The posterior distribution
$\pdf(\params|\data)$ that the parameters take the values $\params$ given
existing data $\data$ can be obtained from Bayes theorem of Equation
\ref{eq:bayes} already introduced on page \pageref{eq:bayes}. Recall that the
prior distribution of the parameters $\pdf(\params)$ reflects our initial
knowledge before any experimental data is acquired, and $\pdf(\data|\params)$
is the conditional probability that the data can be reproduced by the model for
the parameters $\params$. The mapping $\params \rightarrow \like(\params|\data)
\equiv \pdf(\data|\params)$ is the likelihood function. As already mentioned in
Section \ref{subsubsec:nn}, if one assumes that the standardized errors
$\epsilon_{ti}=(\modFun(\inp_{ti},\params)-\dat_{ti})/\sigma_i$ in Equation
\ref{eq:chi2} are normally distributed, $\epsilon \sim \mathcal{N}(0,1)$, then
the likelihood function is proportional to the $\chi^2(\params)$ of Equation
\ref{eq:chi2}, $\like \propto e^{-\chi^2/2}$, and can thus be easily sampled. Once the posterior distribution
has been determined, the probability to observe a new data
$\dat^{*}$ (predictive posterior distribution) is given by
\begin{equation}
\pr(\dat^*|\data) = \int \pdf(\dat^*|\params) \pdf(\params|\data) d\params
\label{eq:pred_post}
\end{equation}
This simply means that the probability of seeing the new data is given by the
probability that the model produces the data given the parameters $\params$
weighted by the probability that the model has said parameters $\params$,
integrated over all possible parameter values.

The appeal of Bayesian calibration is the potential access to the full
posterior distribution of the model parameters. However, this also represents a
bottleneck, since the posterior must be sampled numerically. In practice,
this involves various flavors of Markov-Chain Monte-Carlo (MCMC) techniques,
either the canonical Metropolis-Hastings algorithm \cite{metropolis1953equation,
hastings1970montecarlo} or the Hamiltonian Monte-Carlo (HMC) one, which is more
efficient at providing fully uncorrelated MCMC samples \cite{duane1987hybrid}.
For this reason, HMC sampling has been used largely in ab initio simulations
\cite{svensson2022bayesian,svensson2023bayesian}. The computational cost can be
further reduced by using emulators of the full model, in which case the
posterior distribution is the joint distribution of the model parameters and the hyperparameters of
the emulator. This strategy has been employed in DFT simulations where the
likelihood function was first compressed through a PCA, with the principal
components themselves being then approximated with GPs throughout the region of
interest \cite{schunck2020calibration}.

The first concrete application of the Bayesian approach was again the
determination of the posterior distribution for the parameters of a Skyrme
functional \cite{higdon2015bayesian,mcdonnell2015uncertainty} and soon after of
optical model parameters for (d,p) reactions \cite{lovell2018constraining}.
Later on, this approach was extended to global fits of spherical optical
potentials \cite{pruitt2023uncertaintyquantified}. The two approaches to
calibration -- direct frequentist approach and Bayesian -- were compared for
the case of optical potentials in the special case of deuteron-induced
reactions on heavy ions within a three-body model \cite{king2019direct}. This
study was updated later in \cite{pruitt2024role}.

In recent years, research has shown that the traditional way of Equation
\ref{eq:bayes} to estimate the predictive posterior distribution could fail if
the model is misspecified, that is, if it is intrinsically unable to reproduce
the data \cite{grunwald2018inconsistency}. In fact, an early discussion of this
problem in the context of the nuclear equation of state in neutron stars can be
found in \cite{steiner2015moving}. Several options to generalize the Bayes
formula have been proposed, which often involve replacing the standard
likelihood function $\pdf(\data|\params)$ in Equation \ref{eq:bayes}, e.g.,
by raising it to some power $\lambda$ (power posteriors
\cite{grunwald2018inconsistency}) or directly replacing it by some empirical
function $\exp( -\loss(\data, \params))$ depending on some loss function
$\loss(\data, \params)$ (Gibbs posterior,
\cite{jiang2008gibbs,martin2022chapter}). Note that in these two cases, the
formal consistency from probability theory that underpins Bayes theorem is
broken. A potentially even more relevant avenue to go beyond standard Bayes in
low-energy nuclear theory is based on predictively oriented posteriors
\cite{mclatchie2026predictively}. In that framework, the optimal solution of
the calibration problem is not the one that provides the best parameters given
the data, but the one that provides the best posterior predictive distribution
of Equation \ref{eq:pred_post} given the data. An application of this
methodology to Gaussian processes has recently been proposed
\cite{lau2026predictively}.


\subsection{Propagation of uncertainties}
\label{subsec:prop}

Linear regression offers a straightforward and conceptually simple framework to
propagate uncertainties of model parameters to observables
\cite{dobaczewski2014error}. One of the first examples of uncertainty
propagation thus relied on linearizing Skyrme binding energies with respect to the Skyrme parameters \cite{toivanen2008error}. Very
similar ideas were employed to propagate uncertainties in single-particle
energies computed in the phenomenological mean field theory \cite{dudek2010nuclear}.

\begin{figure}[!htb]
\includegraphics[width=\linewidth]{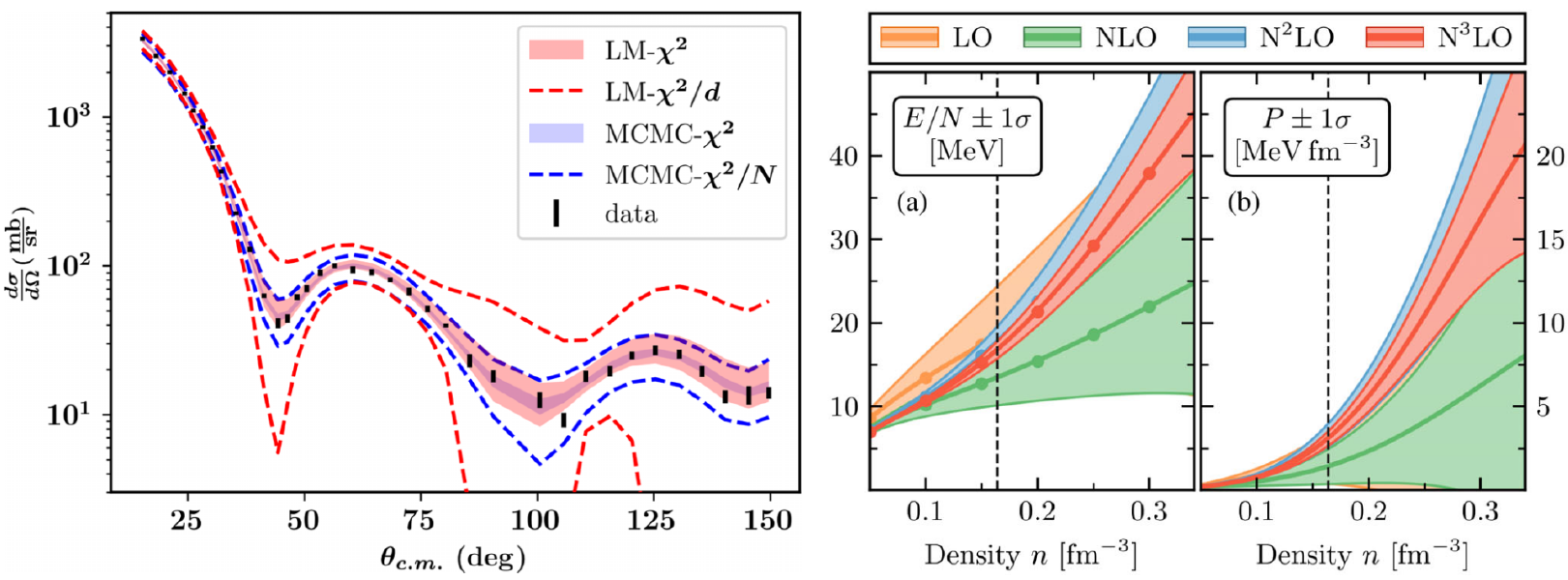}
\caption{Left: Comparison of uncertainty estimates of nuclear cross sections
from optical model parameters. The figure compares calculations in the
Levenberg-Marquard frequentist approach (LM labels) with the ones from a Bayesian
approach, each time with two different choices for the likelihood function.
Taken from \cite{pruitt2024role}
Right: Correlated uncertainties on the energy per particle and pressure of pure
neutron matter in chiral EFT.
Adapted and simplified from \cite{drischler2020how}.}
\label{fig:uq}
\end{figure}

More general estimates of uncertainties based on the covariance and correlation
matrix were introduced for the calibration of Skyrme energy functionals with
composite chi-square functions of the type of Equation \ref{eq:chi2} in
\cite{kortelainen2010nuclear}. Given the covariance matrix $\cov(\params, \params')$, the uncertainty
$\sigma_O$ of an observable $O$ induced by the uncertainties in the parameters $\params$ can be computed
from the simple linear least-square regression formula \cite{brandt2014data}
\begin{equation}
\sigma_O^2 = \sum_{ij}
\left. \frac{\partial O}{\partial \param_i} \right|_{\params=\params^*}
\cov(\param_i, \param_j)
\left. \frac{\partial O}{\partial \param_j} \right|_{\params=\params^*}
\label{eq:cov_prop}
\end{equation}
This approach of estimating and propagating uncertainties was applied
for neutron skins \cite{kortelainen2013neutronskin} and quadrupole moments
\cite{haverinen2017uncertainty} within Skyrme DFT. It was also used to
propagate uncertainties from the fits of chiral EFT potentials at N2LO
\cite{ekstrom2015statistical}, including with a much more precise estimate of
derivatives in Equation \ref{eq:cov_prop} based on AD techniques
\cite{carlsson2016uncertainty}. Similar notions were introduced in nuclear
reaction theory to quantify uncertainties of optical model parameters
\cite{lovell2017uncertainty,king2018uncertainty} and to compare frequentist and
Bayesian approach to UQ \cite{king2019direct,pruitt2024role}. An example of
such a comparison is given in the left panel of Figure \ref{fig:uq}, where the
Bayesian estimate of the confidence interval (in blue) is substantially
smaller than the direct, frequentist estimate.

Bayesian statistics offer a potentially simpler and richer way to propagate
uncertainties by simply sampling the full posterior distribution of model
parameters and computing observables for each sample. The obvious limitation of
this direct scheme is the potentially large computational cost of running
full model evaluations. An early example of direct posterior sampling looked at
how fission barrier heights and the position of the neutron dripline were
affected by uncertainties in the parameters of the Skyrme functional
\cite{higdon2015bayesian,mcdonnell2015uncertainty}. A more complex propagation
scenario, where uncertainties in the parameters of the Syrme functionals
were propagated first to nuclear binding energies and then to nucleosynthesis
abundances, was discussed in \cite{sprouse2020propagation}. One of the most
recent applications is the quantification of uncertainties in the cross section
of $(d,p)$ reactions that originate from the fit of the nuclear optical
potential \cite{catacora-rios2023complete}.


\subsection{Model uncertainties}
\label{subsec:systematic}

In this paper, model or epistemic uncertainties refer to uncertainties that
are tied to a given model -- whether it is a physics or ML model. Effective
field theory and many-body perturbation theory provide a poster-child of such
cases since both rely on truncated expansions. By construction, stopping at any
given order induces uncertainties into the model predictions. The advantage of
such approaches is that one can build a model of the truncation error as a
function of the value of the expansion parameter. The authors of
\cite{furnstahl2015recipe} outlined an overall framework based on Bayesian
methods to leverage the knowledge on a finite set of calculations at different
orders to estimate the truncation error.

This framework was initially applied to estimate the uncertainties of infinite
nuclear matter within the Brueckner-Hartree-Fock theory and two-nucleon only
forces from chiral EFT \cite{hu2019bayesian}. More advanced calculations based
on many-body perturbation theory and including both two- and three-nucleon
forces up to 4$^{\rm th}$ order in the chiral expansion were performed first
for the neutron-matter equation of state (EOS) \cite{drischler2020how} and
later to the nuclear matter EOS \cite{drischler2020quantifying}; see the right
panel of Figure \ref{fig:uq} for an illustration of these results. The same
generic framework was then applied to quantity uncertainties in calculations of
the $n(p,d)\gamma$ cross section within chiral EFT \cite{acharya2022gaussian}.

Machine-learning models themselves are subject to uncertainties. It is most
easily seen in applications with ANNs: the number of layers, of neurons,
potential skip connections, etc. change the model, hence its predictive power.
On a more practical level, the training of a neural network is nothing but the
minimization of a scalar function of many variables. This minimization is
typically done by starting from a random initial point and involves complex
batch techniques to handle the potentially very large size of the vector of
variables. The training is often stopped somewhat arbitrarily based on expert
knowledge. In \cite{huang2025quantifying}, the authors implemented a ML
technique to estimate the aleatoric uncertainties observed in ANN techniques.


\section{AI-AUGMENTED NUCLEAR THEORY}
\label{sec:augmented}

Because of the existence of systematic (model) uncertainties and the
impossibility to formulate and solve an exact calibration problem (in the sense
of: a calibration that would bring the ``best'' possible set of parameters for
a given model), nuclear models remain imperfect. However, machine learning
techniques can be used to build an empirical model of the discrepancy between
any given physics model prediction and experimental data. The quality of the
discrepancy model hinges on the choice of the features that are used to build
it and its ability to be extrapolated far from the training region.

In many instances, competing nuclear theories aim at describing
the same observables but with different hypotheses. A typical example is the
different energy functionals used to compute ground-state properties at the
Hartree-Fock-Bogoliubov level: none of these models reproduce binding energies
exactly, but for a given nucleus, some models may overestimate the binding
while others may underestimate it. In such a case, it can be advantageous to
combine all these models through Bayesian model mixing (or averaging).


\subsection{Discrepancy learning}
\label{subsec:discrepancy}

Building a discrepancy model means that the experimental data can now be
written schematically as \cite{kennedy2001bayesian}
\begin{equation}
\data = \modFun(\inps,\params) + \discr(\inps, \feats ) + \gras{\epsilon}
\end{equation}
where $\modFun(\inps,\params)$ is the initial model characterized by some fixed
parameters $\params$ and $\discr(\inps, \feats)$ is the discrepancy term
evaluated at input $\inps$ (the nucleus, energy, channel, etc.) and a set of
features $\feats$. Feature engineering describes the process of selecting the
features $\feats$ that will maximally improve the predictive power of the model.
As usual, this improvement is dependent on the loss function $\loss$ used.

In the first explorations of discrepancy models in nuclear theory, $Z$ and $N$
were the main features, that is, inputs and features coincide.
For example, the discrepancy of several different mass formulas was modeled
with BNNs at point $\inps = (Z,A)$ using these same proton
and mass numbers as features of the BNN, $\feats=(Z,A)$
\cite{utama2016nucleara,utama2017refining,utama2018validating}. The same
approach was applied to correct the charge radius predictions from relativistic
energy density functional models \cite{utama2016nuclear} and to 2-neutron
separation energies \cite{neufcourt2018bayesian}.
The importance of feature engineering became quickly recognized. Adding
features related to pairing, $\delta = \frac{1}{2} [ (-1)^{Z} + (-1)^{N}]$, and
shell effects, $P = \nu_p\nu_n / (\nu_p + \nu_n)$ with $\nu_{\tau}$ the
difference between the actual particle number of type $\tau$ and the nearest
closed shell, improved the overall quality of the discrepancy model for both
masses \cite{niu2018nuclear} and radii \cite{dong2022novel}. Other examples of
physically-relevant features are $Q_{\beta}$ values for $\beta$-decay rates
\cite{niu2019predictions}, and the mass of fission fragment for fission fragment distributions \cite{wang2019bayesian}.

Most nuclear theory models produce large quantities of intermediate variables
that are not necessarily physical observables.
For example, moments of the density, correlation functions, individual contributions to
the total energy, etc., can
potentially be used as features $\feats$ because they are outputs of the model
at input values $\inps$. This idea was tested to build discrepancy models of
masses in \cite{navarroperez2022controlling}. An important conclusion
was that features can have very different distributions of values across
training, validation and prediction tests, and only robust features, characterized
by similar distributions across all sets, can systematically improve
model predictions far from the training region.


\subsection{Averaging, stacking, and mixing}
\label{subsec:mixing}

Assume $K$ competing models $\modFun_k$ that depend on the same parameters
$\params_k$, the posterior distribution of which $p(\params_k|\data)$ is
known. One may want to leverage the collective knowledge from all
these $K$ models and seek to build a meta-model to better describe the data.
Bayesian model averaging (BMA) and Bayesian model mixing (BMM) are the two main
classes of techniques that formalize this process. BMA implicitly relies on the
fact that one of the models is the true one, while BMM makes no particular
assumptions about the models \cite{kejzlar2020statistical,phillips2021get,
kejzlar2023local}.

In BMA, the probability that some new data takes the
value $\newData$, given previous data $\data$, is expressed as the weighted
average of the probabilities predicted by each of the models,
\begin{equation}
\pr(\newData|\data) = \sum_{k=1}^{K} w_k p(\modFun_k|\data),
\qquad
w_k = \pr(\newData|\modFun_k,\data)
\end{equation}
where $\pr(\newData|\modFun_k,\data)$ is the posterior predictive distribution
of model $\modFun_k$ for the new data $\newData$, and $p(\modFun_k|\data)$ is
the posterior probability that model $\modFun_k$ is the hypothetical true
model (=the weight). While the former is simply obtained from the posterior
distribution of each model, the latter can be written
\begin{equation}
p(\modFun_k|\data) = \frac{p(\modFun_k|\data)p(\modFun_k)}{\sum_{l=1}^{K}p(\modFun_l|\data)p(\modFun_l)}
\label{eq:BMAweight}
\end{equation}
The evidence integrals (or marginal likelihood) $p(\modFun_k|\data)$ are
\begin{equation}
p(\modFun_k|\data) = \int p(\data|\params_k, f_k)p(\params_k|f_k) d\params_k
\end{equation}
with $p(\params_k|f_k)$ the prior distribution of the parameters for model $k$.
In the most general case, computing these integrals can only be done
numerically through MCMC sampling. A simplified version of BMA (uniform,
constant weights) was applied to compute probabilities of existence near the
neutron dripline \cite{neufcourt2019neutron}. The procedure was updated with a
less naive estimate of BMA weights to quantify the location of the proton
dripline \cite{neufcourt2020proton} and the probability of nuclear existence
across the entire chart of isotopes \cite{neufcourt2020quantified}.
As pointed out in \cite{yao2018using} and recalled earlier, BMA is appropriate when one the $K$
models is the true one. This is never the case in nuclear theory, where all
models are approximations of reality. It is thus more
advantageous to relax the condition that the weights of the linear
superposition are given by Equation \ref{eq:BMAweight}. In Bayesian stacking
models, the set of weight $\gras{w}$ is determined instead by minimizing some
carefully designed loss function; see  \cite{yao2018using} and references
therein for a detailed discussion.

A conceptually simple extension of stacking models is to make model weights
input-dependent. The data is now written as the
weighted average of model predictions,
\begin{equation}
\data = \sum_{k=1}^{K} w_{k}(\inps) \modFun_{k}(\inps,\params) + \gras{\epsilon}
\end{equation}
where $\data$ are the observables of interest at inputs $\inps$ and
$\gras{\epsilon}$ the residual error, which are typically assumed to be normal
distributed. The weights of the mixing are now dependent on the input location,
i.e., the nucleus, the energy, reaction channel, etc. This framework is called
either Bayesian hierarchical stacking in Statistics or Bayesian Model Mixing
(BMM) in nuclear theory. The weights of the mixing must satisfy the simplex
condition, $\sum_{k=1}^{K} w_k(\inps)=1$, at all input locations $\inps$ to
ensure that the weighted sum of the predictive posterior distribution
of each model can itself be treated as a probability distribution.
The BMM approach was introduced in nuclear theory for the toy problem of a
zero-dimensional $\phi^4$ theory to provide a reliable interpolation between
the small-$g$ and large-$g$ expansions \cite{semposki2022interpolating}. The
same approach was then applied to obtain constraints for the equation of state
of nuclear matter, where perturbative QCD and chiral EFT provide the two
limiting theories one wishes to mix \cite{semposki2025chiral,
semposki2026microscopic}. Similar techniques were used to predict binding
energies and separation energies within DFT \cite{kejzlar2023local,
giuliani2024model}. To ensure that model weights obey the simplex condition,
they are often drawn from a Dirichlet
distribution. This condition can be relaxed through a log-ratio transformation,
allowing for positive correlations between weights \cite{sharma2025bayesian}.
Since BMM relies on input-dependent weight, its ability to make predictions
outside the training region must be carefully assessed.


\section{CONCLUSIONS}
\label{sec:conclusion}

As should have become clear from this article, by far the most successful
application of AI/ML in nuclear theory has been in building computationally
efficient, accurate emulators of nuclear models.
Our knowledge of the theory itself can be leveraged to design tailor-built
emulators. Intrusive emulators such as eigenvector continuation, reduced basis
models and parametric matrix models are good examples. In addition, training
the AI/ML model (=the emulator) does not require experimental data, which is
limited, but synthetic theoretical data, which can -- at least on paper -- be
generated at will. It is the advent of efficient and accurate emulators that
have made uncertainty quantification and propagation widespread in nuclear
theory, in turn providing new insights into the current limitations of models
of nuclear forces and ability of many-body methods in describing structure
and reaction data.

Applying techniques from artificial intelligence and machine learning to
nuclear theory poses several important challenges. First and foremost is the
issue of data. Nuclear data encompass categorical data (quantum numbers),
discrete scalar quantities (energies, spins, half-lives and probabilities,
transition rates, branching ratios, resonance widths, etc.), and continuous
functions (cross sections, strength functions). Cross sections and half-lives
typically vary over many orders of magnitude. In the language of AI/ML, these
different types of data can be interpreted as different modalities but,
collectively, their total amount is limited, and does not grow rapidly. This is
in stark contrast with the datasets for natural languages or any human-related
activities (disregarding the potential ethical or legal issues of such
datasets). Nuclear theories are also extraordinarily expressive. Given a
Hamiltonian, typically characterized by fewer than 50 parameters or so, not
only can they give a very good account of most of available experimental data,
they can also make rather reliable predictions. For example, spontaneous fission half-lives
vary by up to 30 orders of magnitude, yet current nuclear models can reproduce
them within 2-3 order of magnitude \cite{sanchez-fernandez2026accurate} based
not only on very few parameters, but parameters that were learned from very
different data. Achieving such a level of expressivity is major challenge for
AI/ML methods.

Looking forward, one may thus question whether low-energy nuclear theory will
ever be the most fertile ground for general AI concepts such as, e.g.,
foundational models. In the short term, the field will most likely continue to
deploy more specific ML tools, even tailor-made ones such as ECs, PMMs, to
expand uncertainty quantification, and such tasks will probably be
accelerated by AI tools such as agentic workflows. Beyond this, how exactly
AI/ML will impact nuclear theory remains anyone's guess.


\section{SUMMARY POINTS}
\label{sec:summary}

\begin{enumerate}
\item Low-energy nuclear theory is data poor: experimental data is rather scarce
and theoretical data is often computationally expensive to generate.
\item AI/ML techniques have mostly been used in low-energy nuclear theory to
build efficient and reliable emulators of computationally expensive models.
\item Intrusive emulators such as eigenvector continuation, reduced basis
models or parametric matrix models offer unprecedented accuracy across both
nuclear structure and reaction applications.
\item The widespread adoption of emulators has enabled the systematic
quantification and propagation of theoretical uncertainties in model
predictions, notably through Bayesian inference.
\item Model discrepancy or model mixing techniques can provide both useful
diagnostics about existing theories, and offer short-term improvements of
nuclear data.
\end{enumerate}


\section{FUTURE ISSUES}
\label{sec:future}

\begin{enumerate}
\item The full and rigorous propagation of correlated uncertainties through an
entire nuclear theory pipeline, e.g., from the Hamiltonian to complex outcomes
such as fission or nucleosynthesis, should be achievable in the short term.
\item Beyond accelerating the deployment of computational or coding workflows,
the role and usefulness of AI agents and large-language models need to be
explored further.
\end{enumerate}


\section*{DISCLOSURE STATEMENT}
The authors are not aware of any affiliations, memberships, funding, or
financial holdings that might be perceived as affecting the objectivity of this
review.


\section*{ACKNOWLEDGMENTS}
This work partly performed under the auspices of the US Department of Energy by
the Lawrence Livermore National Laboratory (LLNL) under Contract DE-AC52-07NA27344 and
is partially based upon work supported by the U.S. Department of
Energy, Office of Science, Office of Advanced Scientific Computing Research and
Office of Nuclear Physics, Scientific Discovery through Advanced Computing
(SciDAC) program. Computing support for this work came from the LLNL Institutional Computing Grand Challenge program.


\bibliographystyle{ar-style5}
\bibliography{zotero_output,books,preprints}

@Book{thompson2009nuclear,
  author    = {Thompson, Ian J. and Nunes, Filomena M.},
  publisher = {Cambridge University Press},
  title     = {{Nuclear Reactions for Astrophysics}},
  year      = {2009},
  isbn      = {9780521856355}
}

@Book{brandt2014data,
  author    = {Brandt, S.},
  publisher = {Springer},
  title     = {Data Analysis - Statistical and Computational Methods for Scientists and Engineers},
  year      = {2014},
  isbn      = {978-3-319-03762-2},
}

@Book{bishop2023deep,
  author    = {C.M. Bishop and H. Bishop},
  publisher = {Springer},
  title     = {Deep Learning: Foundations and Concepts},
  year      = {2023},
  isbn      = {978-3031454677},
}

@Book{rabczuk2023machine,
  author    = {Rabczuk, Timeon and Bathe, Klaus-Jurgen},
  publisher = {Springer},
  title     = {{Machine Learning in Modeling and Simulation}},
  year      = {2023},
  doi       = {10.1007/978-3-031-36644-4},
}

@Book{brenner2007mathematical,
  author    = {Brenner, S.C. and {Ridgway Scott}, L.},
  publisher = {Springer New York, NY},
  title     = {{The Mathematical Theory of Finite Element Methods}},
  year      = {2007},
  series    = {Texts in Applied Mathematics},
  doi       = {https://doi.org/10.1007/978-0-387-75934-0},
}

@misc{catacorarios2026emulation,
      title={Emulation of coupled-channels scattering for strongly deformed nuclei},
      author={M. Catacora-Rios and Kyle Beyer and Jin Lei and Filomena Nunes},
      year={2026},
      eprint={2610.03910},
      archivePrefix={arXiv},
      url={https://arxiv.org/abs/2610.03910},
}

@misc{rumsey2026emulators,
      title={All Emulators are Wrong, Many are Useful, and Some are More Useful Than Others: A Reproducible Comparison of Computer Model Surrogates},
      author={Kellin N. Rumsey and Graham C. Gibson and Devin Francom and Reid Morris},
      year={2026},
      eprint={2512.09060},
      archivePrefix={arXiv},
      url={https://arxiv.org/abs/2512.09060},
}

@misc{mclatchie2026predictively,
      title={Predictively Oriented Posteriors},
      author={Yann McLatchie and Badr-Eddine Cherief-Abdellatif and David T. Frazier and Jeremias Knoblauch},
      year={2026},
      eprint={2510.01915},
      archivePrefix={arXiv},
      url={https://arxiv.org/abs/2510.01915},
}

@misc{grunwald2018inconsistency,
      title={Inconsistency of Bayesian Inference for Misspecified Linear Models, and a Proposal for Repairing It},
      author={Peter Grünwald and Thijs van Ommen},
      year={2018},
      eprint={1412.3730},
      archivePrefix={arXiv},
      url={https://arxiv.org/abs/1412.3730},
}

@misc{lau2026predictively,
      title={Predictively Oriented Gaussian Process Posteriors},
      author={Callum Lau and Jeremias Knoblauch and Louis Sharrock},
      year={2026},
      eprint={2610.03201},
      archivePrefix={arXiv},
      url={https://arxiv.org/abs/2610.03201},
}

@article{duane1987hybrid,
  title = {Hybrid Monte Carlo},
  author = {Duane, Simon and Kennedy, A.D. and Pendleton, Brian J. and Roweth, Duncan},
  year = 1987,
  journal = {Phys. Lett. B},
  volume = {195},
  number = {2},
  pages = {216},
  doi = {10.1016/0370-2693(87)91197-X}
}

@article{hastings1970montecarlo,
  title = {Monte Carlo Sampling Methods Using Markov Chains and Their Applications},
  author = {Hastings, W. K.},
  year = 1970,
  journal = {Biometrika},
  volume = {57},
  number = {1},
  pages = {97--109},
  doi = {10.1093/biomet/57.1.97}
}

@misc{cook2026pmmimsrg,
      title={PMM-IMSRG emulator for the nuclear equation of state with quantified uncertainties},
      author={Patrick Cook and Kang Yu and Christian Drischler and Scott K. Bogner},
      year={2026},
      eprint={2607.19773},
      archivePrefix={arXiv},
      primaryClass={nucl-th},
      url={https://arxiv.org/abs/2607.19773},
}

@article{armstrong2025emulators,
  title = {Emulators for Scarce and Noisy Data: Application to Auxiliary-Field Diffusion Monte Carlo for Neutron Matter},
  author = {Armstrong, Cassandra L. and Giuliani, Pablo and Godbey, Kyle and Somasundaram, Rahul and Tews, Ingo},
  journal = {Phys. Rev. Lett.},
  volume = {135},
  issue = {14},
  pages = {142501},
  year = {2025},
  doi = {10.1103/9928-wyjm}
}

@misc{hinohara2026reduced,
      title={Reduced-basis method for linear response within nuclear density functional theory},
      author={Nobuo Hinohara and Xilin Zhang and Jonathan Engel},
      year={2026},
      eprint={2609.03903},
      archivePrefix={arXiv},
      primaryClass={nucl-th},
      url={https://arxiv.org/abs/2609.03903},
}

@misc{daningburg2024novel,
      title={A novel emulator for fission event generators},
      author={Karl Daningburg and A. E. Lovell and R. O'Shaughnessy},
      year={2024},
      eprint={2409.16406},
      archivePrefix={arXiv},
      primaryClass={nucl-th},
      url={https://arxiv.org/abs/2409.16406},
}

@preamble{ "\providecommand{\noopsort}[1]{} " }

@article{phillips2021get,
  title = {Get on the {{BAND}} Wagon: A Bayesian Framework for Quantifying Model Uncertainties in Nuclear Dynamics},
  author = {Phillips, D R and Furnstahl, R J and Heinz, U and Maiti, T and Nazarewicz, W and Nunes, F M and Plumlee, M and Pratola, M T and Pratt, S and Viens, F G and Wild, S M},
  year = 2021,
  journal = {J. Phys. G Nucl. Part. Phys.},
  volume = {48},
  number = {7},
  pages = {072001},
  publisher = {IOP Publishing},
  doi = {10.1088/1361-6471/abf1df}
}

@article{acharya2022gaussian,
  title = {Gaussian process error modeling for chiral effective-field-theory calculations of $np\leftrightarrow d\gamma$ at low energies},
  author = {Acharya, B. and Bacca, S.},
  year = 2022,
  journal = {Phys. Lett. B},
  volume = {827},
  pages = {137011},
  doi = {10.1016/j.physletb.2022.137011},
  langid = {english}
}

@article{adams2021variational,
  title = {Variational {{Monte Carlo Calculations}} of \${{A}}\textbackslash ensuremath\textbraceleft\textbackslash le\textbraceright 4\$ {{Nuclei}} with an {{Artificial Neural-Network Correlator Ansatz}}},
  author = {Adams, Corey and Carleo, Giuseppe and Lovato, Alessandro and Rocco, Noemi},
  year = 2021,
  journal = {Phys. Rev. Lett.},
  volume = {127},
  number = {2},
  pages = {022502},
  publisher = {American Physical Society},
  doi = {10.1103/PhysRevLett.127.022502}
}

@article{anderson2022applications,
  title = {Applications of Reduced-Basis Methods to the Nuclear Single-Particle Spectrum},
  author = {Anderson, Amy L. and O'Donnell, Graham L. and Piekarewicz, J.},
  year = 2022,
  journal = {Phys. Rev. C},
  volume = {106},
  number = {3},
  pages = {L031302},
  publisher = {American Physical Society},
  doi = {10.1103/PhysRevC.106.L031302}
}

@article{belley2026global,
  title = {Global {{Framework}} for {{Emulation}} of {{Nuclear Calculations}}},
  author = {Belley, Antoine and Munoz, Jose M. and Garcia Ruiz, Ronald F.},
  year = 2026,
  journal = {Phys. Rev. Lett.},
  volume = {136},
  number = {8},
  pages = {082501},
  publisher = {American Physical Society},
  doi = {10.1103/mvc3-qdtc}
}

@article{bertsch2005fitting,
  title = {Fitting Theories of Nuclear Binding Energies},
  author = {Bertsch, G. and Sabbey, B. and Uusn{\"a}kki, M.},
  year = 2005,
  journal = {Phys. Rev. C},
  volume = {71},
  number = {5},
  pages = {054311},
  doi = {10.1103/PhysRevC.71.054311}
}

@article{bilionis2013multioutput,
  title = {Multi-Output Separable {{Gaussian}} Process: {{Towards}} an Efficient, Fully {{Bayesian}} Paradigm for Uncertainty Quantification},
  author = {Bilionis, Ilias and Zabaras, Nicholas and Konomi, Bledar A. and Lin, Guang},
  year = 2013,
  journal = {J. Comput. Phys.},
  volume = {241},
  pages = {212},
  doi = {10.1016/j.jcp.2013.01.011},
  langid = {english}
}

@article{blei2017variational,
  title = {Variational {{Inference}}: {{A Review}} for {{Statisticians}}},
  author = {Blei, David M. and Kucukelbir, Alp and McAuliffe, Jon D.},
  year = 2017,
  journal = {J. Am. Stat. Assoc.},
  volume = {112},
  number = {518},
  pages = {859},
  publisher = {Taylor \& Francis},
  doi = {10.1080/01621459.2017.1285773}
}

@article{bogner2013computational,
  title = {Computational Nuclear Quantum Many-Body Problem: {{The UNEDF}} Project},
  author = {Bogner, Scott and Bulgac, Aurel and Carlson, J. and Engel, Jonathan and Fann, George and Furnstahl, Richard J. and Gandolfi, Stefano and Hagen, Gaute and Horoi, Mihai and Johnson, C.},
  year = 2013,
  journal = {Comput. Phys. Commun.},
  volume = {184},
  number = {10},
  pages = {2235},
  doi = {10.1016/j.cpc.2013.05.020}
}

@article{bonilla2022training,
  title = {Training and Projecting: {{A}} Reduced Basis Method Emulator for Many-Body Physics},
  author = {Bonilla, Edgard and Giuliani, Pablo and Godbey, Kyle and Lee, Dean},
  year = 2022,
  journal = {Phys. Rev. C},
  volume = {106},
  number = {5},
  doi = {10.1103/PhysRevC.106.054322},
  langid = {english}
}

@article{carlson2015quantum,
  title = {Quantum {{Monte Carlo}} Methods for Nuclear Physics},
  author = {Carlson, J. and Gandolfi, S. and Pederiva, F. and Pieper, Steven C. and Schiavilla, R. and Schmidt, K. E. and Wiringa, R. B.},
  year = 2015,
  journal = {Rev. Mod. Phys.},
  volume = {87},
  number = {3},
  pages = {1067},
  doi = {10.1103/RevModPhys.87.1067}
}

@article{carlsson2016uncertainty,
  title = {Uncertainty {{Analysis}} and {{Order}}-by-{{Order Optimization}} of {{Chiral Nuclear Interactions}}},
  author = {Carlsson, B. D. and Ekstr{\"o}m, A. and Forss{\'e}n, C. and Str{\"o}mberg, D. Fahlin and Jansen, G. R. and Lilja, O. and Lindby, M. and Mattsson, B. A. and Wendt, K. A.},
  year = 2016,
  journal = {Phys. Rev. X},
  volume = {6},
  number = {1},
  pages = {011019},
  doi = {10.1103/PhysRevX.6.011019}
}

@article{catacora-rios2023complete,
  title = {Complete Quantification of Parametric Uncertainties in ( d , p ) Transfer Reactions},
  author = {{Catacora-Rios}, M. and Lovell, A. E. and Nunes, F. M.},
  year = 2023,
  journal = {Phys. Rev. c},
  volume = {108},
  number = {2},
  doi = {10.1103/PhysRevC.108.024601},
  langid = {english}
}

@article{catacora-rios2026wavefunctionbased,
  title = {Wavefunction-Based Emulation of Coupled-Channels Scattering with Nonaffinely Parametrized Interactions},
  author = {{Catacora-Rios}, M. and Beyer, K. and Giuliani, P. and Godbey, K. and Furnstahl, R. J. and Nunes, F. M.},
  year = 2026,
  journal = {Phys. Rev. C},
  volume = {113},
  number = {4},
  pages = {044623},
  publisher = {American Physical Society},
  doi = {10.1103/tgf9-f2st}
}

@article{chen2014building,
  title = {Building Relativistic Mean Field Models for Finite Nuclei and Neutron Stars},
  author = {Chen, Wei-Chia and Piekarewicz, J.},
  year = 2014,
  journal = {Phys. Rev. C},
  volume = {90},
  number = {4},
  pages = {044305},
  doi = {10.1103/PhysRevC.90.044305}
}

@article{choi2025learning,
  title = {Learning Nuclear Cross Sections across the Chart of Nuclides with Graph Neural Networks},
  author = {Choi, Hongjun and Mitra, Sinjini and Brodksy, Jason and Glatt, Ruben and Holmbeck, Erika and Liu, Shusen and Schunck, Nicolas and Sieverding, Andre and Wendt, Kyle},
  year = 2025,
  journal = {Phys. Rev. C},
  volume = {112},
  number = {4},
  pages = {044601},
  publisher = {American Physical Society},
  doi = {10.1103/4jd4-bnyh}
}

@article{conti2010bayesian,
  title = {Bayesian Emulation of Complex Multi-Output and Dynamic Computer Models},
  author = {Conti, Stefano and O'Hagan, Anthony},
  year = 2010,
  journal = {J. Stat. Plan. Inference},
  volume = {140},
  number = {3},
  pages = {640},
  doi = {10.1016/j.jspi.2009.08.006}
}

@article{cook2025parametric,
  title = {Parametric Matrix Models},
  author = {Cook, Patrick and Jammooa, Danny and {Hjorth-Jensen}, Morten and Lee, Daniel D. and Lee, Dean},
  year = 2025,
  journal = {Nat. Commun},
  volume = {16},
  number = {1},
  pages = {5929},
  publisher = {Nature Publishing Group},
  doi = {10.1038/s41467-025-61362-4},
  copyright = {2025 The Author(s)},
  langid = {english}
}

@phdthesis{cook2026parametric,
  title = {Parametric {{Matrix Models}} for {{Emulation}} in {{Nuclear}} and {{Many-Body Physics}}},
  author = {Cook, Patrick},
  year = 2026,
  langid = {english},
  school = {Michigan State University}
}

@article{demol2020improved,
  title = {Improved Many-Body Expansions from Eigenvector Continuation},
  author = {Demol, P. and Duguet, T. and Ekstr{\"o}m, A. and Frosini, M. and Hebeler, K. and K{\"o}nig, S. and Lee, D. and Schwenk, A. and Som{\`a}, V. and Tichai, A.},
  year = 2020,
  journal = {Phys. Rev. C},
  volume = {101},
  number = {4},
  pages = {041302},
  publisher = {American Physical Society},
  doi = {10.1103/PhysRevC.101.041302}
}

@article{dobaczewski2014error,
  title = {Error {{Estimates}} of {{Theoretical Models}}: A {{Guide}}},
  author = {Dobaczewski, J. and Nazarewicz, W. and Reinhard, P.-G.},
  year = 2014,
  journal = {J. Phys. G: Nucl. Part. Phys.},
  volume = {41},
  pages = {074001},
  doi = {10.1088/0954-3899/41/7/074001}
}

@article{dong2022novel,
  title = {Novel {{Bayesian}} Neural Network Based Approach for Nuclear Charge Radii},
  author = {Dong, Xiao-Xu and An, Rong and Lu, Jun-Xu and Geng, Li-Sheng},
  year = 2022,
  journal = {Phys. Rev. C},
  volume = {105},
  number = {1},
  pages = {014308},
  publisher = {American Physical Society},
  doi = {10.1103/PhysRevC.105.014308}
}

@article{drischler2020how,
  title = {How {{Well Do We Know}} the {{Neutron-Matter Equation}} of {{State}} at the {{Densities Inside Neutron Stars}}? {{A Bayesian Approach}} with {{Correlated Uncertainties}}},
  author = {Drischler, C. and Furnstahl, R. J. and Melendez, J. A. and Phillips, D. R.},
  year = 2020,
  journal = {Phys. Rev. Lett.},
  volume = {125},
  number = {20},
  pages = {202702},
  publisher = {American Physical Society},
  doi = {10.1103/PhysRevLett.125.202702}
}

@article{drischler2020quantifying,
  title = {Quantifying Uncertainties and Correlations in the Nuclear-Matter Equation of State},
  author = {Drischler, C. and Melendez, J. A. and Furnstahl, R. J. and Phillips, D. R.},
  year = 2020,
  journal = {Phys. Rev. C},
  volume = {102},
  number = {5},
  doi = {10.1103/PhysRevC.102.054315},
  langid = {english}
}

@article{drischler2021emulating,
  title = {Toward Emulating Nuclear Reactions Using Eigenvector Continuation},
  author = {Drischler, C. and Quinonez, M. and Giuliani, P. G. and Lovell, A. E. and Nunes, F. M.},
  year = 2021,
  journal = {Phys. Lett. B},
  volume = {823},
  pages = {136777},
  doi = {10.1016/j.physletb.2021.136777}
}

@article{dudek2010nuclear,
  title = {Nuclear {{Hamiltonians}}: The Question of Their Spectral Predictive Power and the Associated Inverse Problem},
  author = {Dudek, J. and Szpak, B. and Porquet, M.-G. and Molique, H. and Rybak, K. and Fornal, B.},
  year = 2010,
  journal = {J. Phys. G: Nucl. Part. Phys.},
  volume = {37},
  number = {6},
  pages = {064031},
  doi = {10.1088/0954-3899/37/6/064031},
  langid = {english}
}

@article{duguet2024colloquium,
  title = {{\emph{Colloquium:}} {{Eigenvector}} Continuation and Projection-Based Emulators},
  author = {Duguet, Thomas and Ekstr{\"o}m, Andreas and Furnstahl, Richard J. and K{\"o}nig, Sebastian and Lee, Dean},
  year = 2024,
  journal = {Rev. Mod. Phys.},
  volume = {96},
  number = {3},
  doi = {10.1103/RevModPhys.96.031002},
  langid = {english}
}

@article{ekstrom2013optimized,
  title = {Optimized {{Chiral Nucleon-Nucleon Interaction}} at {{Next}}-to-{{Next}}-to-{{Leading Order}}},
  author = {Ekstr{\"o}m, A. and Baardsen, G. and Forss{\'e}n, C. and Hagen, G. and {Hjorth-Jensen}, M. and Jansen, G. R. and Machleidt, R. and Nazarewicz, W. and Papenbrock, T. and Sarich, J. and Wild, S. M.},
  year = 2013,
  journal = {Phys. Rev. Lett.},
  volume = {110},
  number = {19},
  pages = {192502},
  doi = {10.1103/PhysRevLett.110.192502}
}

@article{ekstrom2015statistical,
  title = {Statistical Uncertainties of a Chiral Interaction at Next-to-next-to Leading Order},
  author = {Ekstr{\"o}m, A. and Carlsson, B. D. and Wendt, K. A. and Forss{\'e}n, C. and Jensen, M. Hjorth and Machleidt, R. and Wild, S. M.},
  year = 2015,
  journal = {J. Phys. G: Nucl. Part. Phys.},
  volume = {42},
  number = {3},
  pages = {034003},
  doi = {10.1088/0954-3899/42/3/034003},
  langid = {english}
}

@article{ekstrom2019global,
  title = {Global {{Sensitivity Analysis}} of {{Bulk Properties}} of an {{Atomic Nucleus}}},
  author = {Ekstr{\"o}m, Andreas and Hagen, Gaute},
  year = 2019,
  journal = {Phys. Rev. Lett.},
  volume = {123},
  number = {25},
  pages = {252501},
  publisher = {American Physical Society},
  doi = {10.1103/PhysRevLett.123.252501}
}

@article{fore2023dilute,
  title = {Dilute Neutron Star Matter from Neural-Network Quantum States},
  author = {Fore, Bryce and Kim, Jane M. and Carleo, Giuseppe and {Hjorth-Jensen}, Morten and Lovato, Alessandro and Piarulli, Maria},
  year = 2023,
  journal = {Phys. Rev. Res.},
  volume = {5},
  number = {3},
  doi = {10.1103/PhysRevResearch.5.033062},
  langid = {english}
}

@article{frame2018eigenvector,
  title = {Eigenvector {{Continuation}} with {{Subspace Learning}}},
  author = {Frame, Dillon and He, Rongzheng and Ipsen, Ilse and Lee, Daniel and Lee, Dean and Rrapaj, Ermal},
  year = 2018,
  journal = {Phys. Rev. Lett.},
  volume = {121},
  number = {3},
  doi = {10.1103/PhysRevLett.121.032501},
  langid = {english}
}

@article{furnstahl2015recipe,
  title = {A Recipe for {{EFT}} Uncertainty Quantification in Nuclear Physics},
  author = {Furnstahl, R. J. and Phillips, D. R. and Wesolowski, S.},
  year = 2015,
  journal = {J. Phys. G: Nucl. Part. Phys.},
  volume = {42},
  number = {3},
  pages = {034028},
  doi = {10.1088/0954-3899/42/3/034028},
  langid = {english}
}

@article{furnstahl2020efficient,
  title = {Efficient Emulators for Scattering Using Eigenvector Continuation},
  author = {Furnstahl, R.J. and Garcia, A.J. and Millican, P.J. and Zhang, Xilin},
  year = 2020,
  journal = {Phys. Lett. B},
  volume = {809},
  pages = {135719},
  doi = {10.1016/j.physletb.2020.135719},
  langid = {english}
}

@article{giuliani2023bayes,
  title = {Bayes Goes Fast: {{Uncertainty}} Quantification for a Covariant Energy Density Functional Emulated by the Reduced Basis Method},
  author = {Giuliani, Pablo and Godbey, Kyle and Bonilla, Edgard and Viens, Frederi and Piekarewicz, Jorge},
  year = 2023,
  journal = {Front. Phys.},
  volume = {10},
  publisher = {Frontiers},
  doi = {10.3389/fphy.2022.1054524},
  langid = {english}
}

@article{giuliani2024model,
  title = {Model Orthogonalization and {{Bayesian}} Forecast Mixing via Principal Component Analysis},
  author = {Giuliani, P. and Godbey, K. and Kejzlar, V. and Nazarewicz, W.},
  year = 2024,
  journal = {Phys. Rev. Res.},
  volume = {6},
  number = {3},
  doi = {10.1103/PhysRevResearch.6.033266},
  langid = {english}
}

@article{gnech2021nuclei,
  title = {Nuclei with {{Up}} to \$\$\textbackslash varvec\textbraceleft{{A}}=6\textbraceright\$\${{Nucleons}} with {{Artificial Neural Network Wave Functions}}},
  author = {Gnech, Alex and Adams, Corey and Brawand, Nicholas and Carleo, Giuseppe and Lovato, Alessandro and Rocco, Noemi},
  year = 2021,
  journal = {Few-Body Syst.},
  volume = {63},
  number = {1},
  pages = {7},
  doi = {10.1007/s00601-021-01706-0},
  langid = {english}
}

@article{gnech2024distilling,
  title = {Distilling the {{Essential Elements}} of {{Nuclear Binding}} via {{Neural-Network Quantum States}}},
  author = {Gnech, Alex and Fore, Bryce and Tropiano, Anthony J. and Lovato, Alessandro},
  year = 2024,
  journal = {Phys. Rev. lett.},
  volume = {133},
  number = {14},
  doi = {10.1103/PhysRevLett.133.142501},
  langid = {english}
}

@incollection{goan2020bayesian,
  title = {Bayesian {{Neural Networks}}: {{An Introduction}} and {{Survey}}},
  booktitle = {Case {{Studies}} in {{Applied Bayesian Data Science}}: {{CIRM Jean-Morlet Chair}}, {{Fall}} 2018},
  author = {Goan, Ethan and Fookes, Clinton},
  editor = {Mengersen, Kerrie L. and Pudlo, Pierre and Robert, Christian P.},
  year = 2020,
  pages = {45--87},
  publisher = {Springer International Publishing},
  address = {Cham},
  doi = {10.1007/978-3-030-42553-1_3},
  isbn = {978-3-030-42553-1},
  langid = {english}
}

@article{hagen2014coupledcluster,
  title = {Coupled-Cluster Computations of Atomic Nuclei},
  author = {Hagen, G. and Papenbrock, T. and {Hjorth-Jensen}, M. and Dean, D. J.},
  year = 2014,
  journal = {Rep. Prog. Phys.},
  volume = {77},
  number = {9},
  pages = {096302},
  doi = {10.1088/0034-4885/77/9/096302},
  langid = {english}
}

@article{haverinen2017uncertainty,
  title = {Uncertainty Propagation within the {{UNEDF}} Models},
  author = {Haverinen, T. and Kortelainen, M.},
  year = 2017,
  journal = {J. Phys. G: Nucl. Part. Phys.},
  volume = {44},
  number = {4},
  pages = {044008},
  doi = {10.1088/1361-6471/aa5e07},
  langid = {english}
}

@article{hergert2016inmedium,
  title = {The {{In-Medium Similarity Renormalization Group}}: {{A}} Novel Ab Initio Method for Nuclei},
  author = {Hergert, H. and Bogner, S. K. and Morris, T. D. and Schwenk, A. and Tsukiyama, K.},
  year = 2016,
  journal = {Phys. Rep.},
  series = {Memorial {{Volume}} in {{Honor}} of {{Gerald E}}. {{Brown}}},
  volume = {621},
  number = {Supplement C},
  pages = {165},
  doi = {10.1016/j.physrep.2015.12.007}
}

@article{higdon2015bayesian,
  title = {A {{Bayesian}} Approach for Parameter Estimation and Prediction Using a Computationally Intensive Model},
  author = {Higdon, Dave and McDonnell, Jordan D. and Schunck, Nicolas and Sarich, Jason and Wild, Stefan M.},
  year = 2015,
  journal = {J. Phys. G: Nucl. Part. Phys.},
  volume = {42},
  number = {3},
  pages = {034009},
  doi = {10.1088/0954-3899/42/3/034009},
  langid = {english}
}

@article{hizawa2024nonempirical,
  title = {Nonempirical Shape Dynamics of Heavy Nuclei with Multitask Deep Learning},
  author = {Hizawa, N. and Hagino, K.},
  year = 2024,
  journal = {Phys. Rev. C},
  volume = {109},
  number = {1},
  pages = {014312},
  publisher = {American Physical Society},
  doi = {10.1103/PhysRevC.109.014312}
}

@article{hohenberg1964inhomogeneous,
  title = {Inhomogeneous {{Electron Gas}}},
  author = {Hohenberg, P. and Kohn, W.},
  year = 1964,
  journal = {Phys. Rev.},
  volume = {136},
  number = {3B},
  pages = {B864},
  doi = {10.1103/PhysRev.136.B864}
}

@article{hu2019bayesian,
  title = {Bayesian Truncation Errors in Equations of State of Nuclear Matter with Chiral Nucleon-Nucleon Potentials},
  author = {Hu, Jinniu and Wei, Peiyu and Zhang, Ying},
  year = 2019,
  journal = {Phys. Lett. B},
  volume = {798},
  pages = {134982},
  doi = {10.1016/j.physletb.2019.134982}
}

@article{huang2025quantifying,
  title = {Quantifying Uncertainty in Machine Learning for Nuclear Binding Energy},
  author = {Huang, Mengyao and Wendt, Kyle A. and Schunck, Nicolas F. and Holmbeck, Erika M.},
  year = 2025,
  journal = {Phys. Rev. C},
  volume = {112},
  number = {3},
  pages = {034317},
  publisher = {American Physical Society},
  doi = {10.1103/tdk4-c4tp}
}

@phdthesis{jammooadanny2025novel,
  title = {A {{Novel Framework}} for {{Machine Learning}}},
  author = {{Jammooa, Danny}},
  year = 2025,
  doi = {10.25335/DRNC-5685},
  school = {Michigan State University}
}

@article{jiang2008gibbs,
  title = {Gibbs Posterior for Variable Selection in High-Dimensional Classification and Data Mining},
  author = {Jiang, Wenxin and Tanner, Martin A.},
  year = 2008,
  journal = {Ann. Statist.},
  volume = {36},
  number = {5},
  pages = {2207},
  doi = {10.1214/07-AOS547},
  langid = {english}
}

@article{jin2025surrogate,
  title = {Surrogate Models for Linear Response},
  author = {Jin, L. and Ravli{\'c}, A. and Giuliani, P. and Godbey, K. and Nazarewicz, W.},
  year = 2025,
  journal = {Phys. Rev. Res.},
  volume = {7},
  number = {4},
  pages = {043347},
  publisher = {American Physical Society},
  doi = {10.1103/vvxs-3mnk}
}

@article{kejzlar2020statistical,
  title = {Statistical Aspects of Nuclear Mass Models},
  author = {Kejzlar, V. and Neufcourt, L. and Nazarewicz, W. and Reinhard, P.-G.},
  year = 2020,
  journal = {J. Phys. G: Nucl. Part. Phys.},
  volume = {47},
  number = {9},
  pages = {094001},
  publisher = {IOP Publishing},
  doi = {10.1088/1361-6471/ab907c},
  langid = {english}
}

@article{kejzlar2023local,
  title = {Local {{Bayesian Dirichlet}} Mixing of Imperfect Models},
  author = {Kejzlar, Vojtech and Neufcourt, L{\'e}o and Nazarewicz, Witold},
  year = 2023,
  journal = {Sci. Rep.},
  volume = {13},
  number = {1},
  pages = {19600},
  publisher = {Nature Publishing Group},
  doi = {10.1038/s41598-023-46568-0},
  copyright = {2023 The Author(s)},
  langid = {english}
}

@article{kennedy2001bayesian,
  title = {Bayesian Calibration of Computer Models},
  author = {Kennedy, Marc C. and O'Hagan, Anthony},
  year = 2001,
  journal = {J. R. Statis. Soc.},
  volume = {63},
  number = {3},
  pages = {425},
  doi = {10.1111/1467-9868.00294},
  copyright = {2001 Royal Statistical Society},
  langid = {english}
}

@article{king2018uncertainty,
  title = {Uncertainty Quantification Due to Optical Potentials in Models for (\$d,P\$) Reactions},
  author = {King, G. B. and Lovell, A. E. and Nunes, F. M.},
  year = 2018,
  journal = {Phys. Rev. C},
  volume = {98},
  number = {4},
  pages = {044623},
  publisher = {American Physical Society},
  doi = {10.1103/PhysRevC.98.044623}
}

@article{king2019direct,
  title = {Direct {{Comparison}} between {{Bayesian}} and {{Frequentist Uncertainty Quantification}} for {{Nuclear Reactions}}},
  author = {King, G. B. and Lovell, A. E. and Neufcourt, L. and Nunes, F. M.},
  year = 2019,
  journal = {Phys. Rev. Lett.},
  volume = {122},
  number = {23},
  pages = {232502},
  publisher = {American Physical Society},
  doi = {10.1103/PhysRevLett.122.232502}
}

@article{kingma2019introduction,
  title = {An {{Introduction}} to {{Variational Autoencoders}}},
  author = {Kingma, Diederik P. and Welling, Max},
  year = 2019,
  journal = {Found. Trends Mach. Learn.},
  volume = {12},
  number = {4},
  pages = {307},
  doi = {10.1561/2200000056}
}

@article{kortelainen2010nuclear,
  title = {Nuclear Energy Density Optimization},
  author = {Kortelainen, M. and Lesinski, T. and Mor{\'e}, J. and Nazarewicz, W. and Sarich, J. and Schunck, N. and Stoitsov, M. V. and Wild, S.},
  year = 2010,
  journal = {Phys. Rev. C},
  volume = {82},
  number = {2},
  pages = {024313},
  doi = {10.1103/PhysRevC.82.024313}
}

@article{kortelainen2012nuclear,
  title = {Nuclear Energy Density Optimization: {{Large}} Deformations},
  author = {Kortelainen, M. and McDonnell, J. and Nazarewicz, W. and Reinhard, P.-G. and Sarich, J. and Schunck, N. and Stoitsov, M. V. and Wild, S. M.},
  year = 2012,
  journal = {Phys. Rev. C},
  volume = {85},
  number = {2},
  pages = {024304},
  doi = {10.1103/PhysRevC.85.024304}
}

@article{kortelainen2013neutronskin,
  title = {Neutron-Skin Uncertainties of {{Skyrme}} Energy Density Functionals},
  author = {Kortelainen, M. and Erler, J. and Nazarewicz, W. and Birge, N. and Gao, Y. and Olsen, E.},
  year = 2013,
  journal = {Phys. Rev. C},
  volume = {88},
  number = {3},
  pages = {031305},
  doi = {10.1103/PhysRevC.88.031305}
}

@article{kortelainen2014nuclear,
  title = {Nuclear Energy Density Optimization: {{Shell}} Structure},
  author = {Kortelainen, M. and McDonnell, J. and Nazarewicz, W. and Olsen, E. and Reinhard, P.-G. and Sarich, J. and Schunck, N. and Wild, S. M. and Davesne, D. and Erler, J. and Pastore, A.},
  year = 2014,
  journal = {Phys. Rev. C},
  volume = {89},
  number = {5},
  pages = {054314},
  doi = {10.1103/PhysRevC.89.054314}
}

@article{kovachki2023neural,
  title = {Neural {{Operator}}: {{Learning Maps Between Function Spaces With Applications}} to {{PDEs}}},
  author = {Kovachki, Nikola and Li, Zongyi and Liu, Burigede and Azizzadenesheli, Kamyar and Bhattacharya, Kaushik and Stuart, Andrew and Anandkumar, Anima},
  year = 2023,
  journal = {J. Mach. Learn. Res.},
  volume = {24},
  number = {89},
  pages = {1--97}
}

@article{lange2024architectures,
  title = {From Architectures to Applications: A Review of Neural Quantum States},
  author = {Lange, Hannah and {Van de Walle}, Anka and Abedinnia, Atiye and Bohrdt, Annabelle},
  year = 2024,
  journal = {Quantum Sci. Technol.},
  volume = {9},
  number = {4},
  pages = {040501},
  publisher = {IOP Publishing},
  doi = {10.1088/2058-9565/ad7168},
  langid = {english}
}

@article{lasseri2020taming,
  title = {Taming {{Nuclear Complexity}} with a {{Committee}} of {{Multilayer Neural Networks}}},
  author = {Lasseri, Rapha{\"e}l-David and Regnier, David and Ebran, Jean-Paul and Penon, Antonin},
  year = 2020,
  journal = {Phys. Rev. Lett.},
  volume = {124},
  number = {16},
  pages = {162502},
  publisher = {American Physical Society},
  doi = {10.1103/PhysRevLett.124.162502}
}

@article{lasseri2024generative,
  title = {Generative Deep-Learning Reveals Collective Variables of {{Fermionic}} Systems},
  author = {Lasseri, Rapha{\"e}l-David and Regnier, David and Frosini, Mika{\"e}l and Verriere, Marc and Schunck, Nicolas},
  year = 2024,
  journal = {Phys. Rev. C},
  volume = {109},
  number = {6},
  pages = {064612},
  publisher = {American Physical Society},
  doi = {10.1103/PhysRevC.109.064612}
}

@article{lay2024neural,
  title = {Neural Network Emulation of Spontaneous Fission},
  author = {Lay, Daniel and Flynn, Eric and Giuliani, Samuel A. and Nazarewicz, Witold and Neufcourt, L{\'e}o},
  year = 2024,
  journal = {Phys. Rev. C},
  volume = {109},
  number = {4},
  pages = {044305},
  publisher = {American Physical Society},
  doi = {10.1103/PhysRevC.109.044305}
}

@article{lin2021multioutput,
  title = {Multi-Output {{Gaussian}} Process Prediction for Computationally Expensive Problems with Multiple Levels of Fidelity},
  author = {Lin, Quan and Hu, Jiexiang and Zhou, Qi and Cheng, Yuansheng and Hu, Zhen and Couckuyt, Ivo and Dhaene, Tom},
  year = 2021,
  journal = {Knowl.-Based Syst.},
  volume = {227},
  pages = {107151},
  doi = {10.1016/j.knosys.2021.107151}
}

@article{lovato2022hiddennucleons,
  title = {Hidden-Nucleons Neural-Network Quantum States for the Nuclear Many-Body Problem},
  author = {Lovato, Alessandro and Adams, Corey and Carleo, Giuseppe and Rocco, Noemi},
  year = 2022,
  journal = {Phys. Rev. Res.},
  volume = {4},
  number = {4},
  doi = {10.1103/PhysRevResearch.4.043178},
  langid = {english}
}

@article{lovell2017uncertainty,
  title = {Uncertainty Quantification for Optical Model Parameters},
  author = {Lovell, A. E. and Nunes, F. M. and Sarich, J. and Wild, S. M.},
  year = 2017,
  journal = {Phys. Rev. C},
  volume = {95},
  number = {2},
  pages = {024611},
  publisher = {American Physical Society},
  doi = {10.1103/PhysRevC.95.024611}
}

@article{lovell2018constraining,
  title = {Constraining Transfer Cross Sections Using {{Bayes}}' Theorem},
  author = {Lovell, A. E. and Nunes, F. M.},
  year = 2018,
  journal = {Phys. Rev. C},
  volume = {97},
  number = {6},
  pages = {064612},
  publisher = {American Physical Society},
  doi = {10.1103/PhysRevC.97.064612}
}

@article{lovell2020quantifying,
  title = {Quantifying Uncertainties on Fission Fragment Mass Yields with Mixture Density Networks},
  author = {Lovell, A. E. and Mohan, A. T. and Talou, P.},
  year = 2020,
  journal = {J. Phys. G: Nucl. Part. Phys.},
  volume = {47},
  number = {11},
  pages = {114001},
  publisher = {IOP Publishing},
  doi = {10.1088/1361-6471/ab9f58},
  langid = {english}
}

@article{lovell2022nuclear,
  title = {Nuclear Masses Learned from a Probabilistic Neural Network},
  author = {Lovell, A. E. and Mohan, A. T. and Sprouse, T. M. and Mumpower, M. R.},
  year = 2022,
  journal = {Phys. Rev. C},
  volume = {106},
  number = {1},
  pages = {014305},
  publisher = {American Physical Society},
  doi = {10.1103/PhysRevC.106.014305}
}

@article{machleidt2016chiral,
  title = {Chiral {{EFT}} Based Nuclear Forces: Achievements and Challenges},
  author = {Machleidt, R. and Sammarruca, F.},
  year = 2016,
  journal = {Phys. Scr.},
  volume = {91},
  number = {8},
  pages = {083007},
  doi = {10.1088/0031-8949/91/8/083007}
}

@incollection{martin2022chapter,
  title = {Chapter 1 - {{Direct Gibbs}} Posterior Inference on Risk Minimizers: {{Construction}}, Concentration, and Calibration},
  booktitle = {Advancements in {{Bayesian Methods}} and {{Implementation}}},
  author = {Martin, Ryan and Syring, Nicholas},
  editor = {Srinivasa Rao, Arni S. R. and Young, G. Alastair and Rao, C. R.},
  year = 2022,
  series = {Handbook of {{Statistics}}},
  volume = {47},
  pages = {1--41},
  publisher = {Elsevier},
  doi = {10.1016/bs.host.2022.06.004}
}

@article{mcdonnell2015uncertainty,
  title = {Uncertainty {{Quantification}} for {{Nuclear Density Functional Theory}} and {{Information Content}} of {{New Measurements}}},
  author = {McDonnell, J. D. and Schunck, N. and Higdon, D. and Sarich, J. and Wild, S. M. and Nazarewicz, W.},
  year = 2015,
  journal = {Phys. Rev. Lett.},
  volume = {114},
  number = {12},
  pages = {122501},
  doi = {10.1103/PhysRevLett.114.122501}
}

@article{melendez2021fast,
  title = {Fast \& Accurate Emulation of Two-Body Scattering Observables without Wave Functions},
  author = {Melendez, J.A. and Drischler, C. and Garcia, A.J. and Furnstahl, R.J. and Zhang, Xilin},
  year = 2021,
  journal = {Phys. Lett. B},
  volume = {821},
  pages = {136608},
  doi = {10.1016/j.physletb.2021.136608},
  langid = {english}
}

@article{melendez2022model,
  title = {Model Reduction Methods for Nuclear Emulators},
  author = {Melendez, J. A. and Drischler, C. and Furnstahl, R. J. and Garcia, A. J. and Zhang, Xilin},
  year = 2022,
  journal = {J. Phys. G: Nucl. Part. Phys.},
  volume = {49},
  number = {10},
  pages = {102001},
  publisher = {IOP Publishing},
  doi = {10.1088/1361-6471/ac83dd},
  langid = {english}
}

@article{metropolis1953equation,
  title = {Equation of {{State Calculations}} by {{Fast Computing Machines}}},
  author = {Metropolis, Nicholas and Rosenbluth, Arianna W. and Rosenbluth, Marshall N. and Teller, Augusta H. and Teller, Edward},
  year = 1953,
  journal = {J. Chem. Phys.},
  volume = {21},
  number = {6},
  pages = {1087},
  doi = {10.1063/1.1699114}
}

@article{moller2016nuclear,
  title = {Nuclear ground-state masses and deformations: FRDM (2012)},
  author = {M{\"o}ller, P. and Sierk, A. J. and Ichikawa, T. and Sagawa, H.},
  year = 2016,
  journal = {Atom. Data Nuc. Data Tab.},
  volume = {109},
  pages = {1},
  doi = {10.1016/j.adt.2015.10.002}
}

@article{mumpower2022physically,
  title = {Physically Interpretable Machine Learning for Nuclear Masses},
  author = {Mumpower, M. R. and Sprouse, T. M. and Lovell, A. E. and Mohan, A. T.},
  year = 2022,
  journal = {Phys. Rev. C},
  volume = {106},
  number = {2},
  pages = {L021301},
  publisher = {American Physical Society},
  doi = {10.1103/PhysRevC.106.L021301}
}

@article{navarroperez2022controlling,
  title = {Controlling Extrapolations of Nuclear Properties with Feature Selection},
  author = {Navarro P{\'e}rez, Rodrigo and Schunck, Nicolas},
  year = 2022,
  journal = {Phys. Lett. B},
  volume = {833},
  pages = {137336},
  doi = {10.1016/j.physletb.2022.137336},
  langid = {english}
}

@article{neufcourt2018bayesian,
  title = {Bayesian Approach to Model-Based Extrapolation of Nuclear Observables},
  author = {Neufcourt, L{\'e}o and Cao, Yuchen and Nazarewicz, Witold and Viens, Frederi},
  year = 2018,
  journal = {Phys. Rev. C},
  volume = {98},
  number = {3},
  pages = {034318},
  doi = {10.1103/PhysRevC.98.034318}
}

@article{neufcourt2019neutron,
  title = {Neutron {{Drip Line}} in the {{Ca Region}} from {{Bayesian Model Averaging}}},
  author = {Neufcourt, L{\'e}o and Cao, Yuchen and Nazarewicz, Witold and Olsen, Erik and Viens, Frederi},
  year = 2019,
  journal = {Phys. Rev. Lett.},
  volume = {122},
  number = {6},
  pages = {062502},
  doi = {10.1103/PhysRevLett.122.062502},
  langid = {english}
}

@article{neufcourt2020proton,
  title = {Beyond the Proton Drip Line: {{Bayesian}} Analysis of Proton-Emitting Nuclei},
  author = {Neufcourt, L{\'e}o and Cao, Yuchen and Giuliani, Samuel and Nazarewicz, Witold and Olsen, Erik and Tarasov, Oleg B.},
  year = 2020,
  journal = {Phys. Rev. C},
  volume = {101},
  number = {1},
  pages = {014319},
  publisher = {American Physical Society},
  doi = {10.1103/PhysRevC.101.014319}
}

@article{neufcourt2020quantified,
  title = {Quantified Limits of the Nuclear Landscape},
  author = {Neufcourt, L{\'e}o and Cao, Yuchen and Giuliani, Samuel A. and Nazarewicz, Witold and Olsen, Erik and Tarasov, Oleg B.},
  year = 2020,
  journal = {Phys. Rev. C},
  volume = {101},
  number = {4},
  pages = {044307},
  publisher = {American Physical Society},
  doi = {10.1103/PhysRevC.101.044307}
}

@article{niu2018nuclear,
  title = {Nuclear Mass Predictions Based on {{Bayesian}} Neural Network Approach with Pairing and Shell Effects},
  author = {Niu, Z. M. and Liang, H. Z.},
  year = 2018,
  journal = {Phys. Lett. B},
  volume = {778},
  pages = {48},
  doi = {10.1016/j.physletb.2018.01.002},
  langid = {english}
}

@article{niu2019predictions,
  title = {Predictions of Nuclear $\beta$-Decay Half-Lives with Machine Learning and Their Impact on r-Process Nucleosynthesis},
  author = {Niu, Z. M. and Liang, H. Z. and Sun, B. H. and Long, W. H. and Niu, Y. F.},
  year = 2019,
  journal = {Phys. Rev. C},
  volume = {99},
  number = {6},
  pages = {064307},
  doi = {10.1103/PhysRevC.99.064307}
}

@article{noack2024unifying,
  title = {A Unifying Perspective on Non-Stationary Kernels for Deeper {{Gaussian}} Processes},
  author = {Noack, Marcus M. and Luo, Hengrui and Risser, Mark D.},
  year = 2024,
  journal = {APL Mach. Learn.},
  volume = {2},
  number = {1},
  pages = {010902},
  doi = {10.1063/5.0176963}
}

@article{odell2024rose,
  title = {{{ROSE}}: {{A}} Reduced-Order Scattering Emulator for Optical Models},
  author = {Odell, D. and Giuliani, P. and Beyer, K. and {Catacora-Rios}, M. and Chan, M. Y.-H. and Bonilla, E. and Furnstahl, R. J. and Godbey, K. and Nunes, F. M.},
  year = 2024,
  journal = {Phys. Rev. C},
  volume = {109},
  number = {4},
  pages = {044612},
  publisher = {American Physical Society},
  doi = {10.1103/PhysRevC.109.044612}
}

@article{parnes2026nuclear,
  title = {Nuclear {{Responses}} with {{Neural-Network Quantum States}}},
  author = {Parnes, Elad and Barnea, Nir and Carleo, Giuseppe and Lovato, Alessandro and Rocco, Noemi and Zhang, Xilin},
  year = 2026,
  journal = {Phys. Rev. Lett.},
  volume = {136},
  number = {3},
  pages = {032501},
  publisher = {American Physical Society},
  doi = {10.1103/tlqz-nw28}
}

@article{pastore2017new,
  title = {A New Statistical Method for the Structure of the Inner Crust of Neutron Stars},
  author = {Pastore, A. and Shelley, M. and Baroni, S. and Diget, C. A.},
  year = 2017,
  journal = {J. Phys. G: Nucl. Part. Phys.},
  volume = {44},
  number = {9},
  pages = {094003},
  publisher = {IOP Publishing},
  doi = {10.1088/1361-6471/aa8207},
  langid = {english}
}

@article{pastore2021extrapolating,
  title = {Extrapolating from Neural Network Models: A Cautionary Tale},
  author = {Pastore, A. and Carnini, M.},
  year = 2021,
  journal = {J. Phys. G: Nucl. Part. Phys.},
  volume = {48},
  number = {8},
  pages = {084001},
  publisher = {IOP Publishing},
  doi = {10.1088/1361-6471/abf08a},
  langid = {english}
}

@article{pfau2020initio,
  title = {Ab Initio Solution of the Many-Electron {{Schr}}\textbackslash "odinger Equation with Deep Neural Networks},
  author = {Pfau, David and Spencer, James S. and Matthews, Alexander G. D. G. and Foulkes, W. M. C.},
  year = 2020,
  journal = {Phys. Rev. Res.},
  volume = {2},
  number = {3},
  pages = {033429},
  publisher = {American Physical Society},
  doi = {10.1103/PhysRevResearch.2.033429}
}

@article{pruitt2023uncertaintyquantified,
  title = {Uncertainty-Quantified Phenomenological Optical Potentials for Single-Nucleon Scattering},
  author = {Pruitt, C. D. and Escher, J. E. and Rahman, R.},
  year = 2023,
  journal = {Phys. Rev. C},
  volume = {107},
  number = {1},
  pages = {014602},
  publisher = {American Physical Society},
  doi = {10.1103/PhysRevC.107.014602}
}

@article{pruitt2024role,
  title = {Role of the Likelihood for Elastic Scattering Uncertainty Quantification},
  author = {Pruitt, C. D. and Lovell, A. E. and Hebborn, C. and Nunes, F. M.},
  year = 2024,
  journal = {Phys. Rev. C},
  volume = {110},
  number = {6},
  doi = {10.1103/PhysRevC.110.064606},
  langid = {english}
}

@book{rasmussen2006gaussian,
  title = {Gaussian Processes for Machine Learning},
  author = {Rasmussen, Carl Edward and Williams, Christopher K. I.},
  year = 2006,
  series = {Adaptive Computation and Machine Learning},
  publisher = {MIT Press},
  address = {Cambridge, Mass},
  isbn = {978-0-262-18253-9},
  langid = {english},
  lccn = {QA274.4 .R37 2006}
}

@article{robledomoreno2022fermionic,
  title = {Fermionic Wave Functions from Neural-Network Constrained Hidden States},
  author = {Robledo Moreno, Javier and Carleo, Giuseppe and Georges, Antoine and Stokes, James},
  year = 2022,
  journal = {Proc. Natl. Acad. Sci. U.S.A.},
  volume = {119},
  number = {32},
  pages = {e2122059119},
  doi = {10.1073/pnas.2122059119},
  langid = {english}
}

@article{sanchez-fernandez2026accurate,
  title = {Accurate Spontaneous Fission Half-Lives from a Microscopic Large-Scale Nuclear Structure Model},
  author = {{S{\'a}nchez-Fern{\'a}ndez}, A. and Bara, S. and Ryssens, W. and Goriely, S.},
  year = 2026,
  journal = {Phys. Lett. B},
  volume = {874},
  pages = {140287},
  doi = {10.1016/j.physletb.2026.140287}
}

@article{schindler2009bayesian,
  title = {Bayesian Methods for Parameter Estimation in Effective Field Theories},
  author = {Schindler, M. R. and Phillips, D. R.},
  year = 2009,
  journal = {Ann. Phys.},
  volume = {324},
  number = {3},
  pages = {682},
  doi = {10.1016/j.aop.2008.09.003}
}

@book{schunck2019energy,
  title = {Energy Density Functional Methods for Atomic Nuclei.},
  author = {Schunck, Nicolas},
  year = 2019,
  series = {{{IOP Expanding Physics}}},
  publisher = {IOP Publishing},
  address = {Bristol, UK},
  isbn = {978-0-7503-1423-7},
  langid = {english}
}

@article{schunck2020calibration,
  title = {Calibration of Energy Density Functionals with Deformed Nuclei},
  author = {Schunck, N. and O'Neal, J. and Grosskopf, M. and Lawrence, E. and Wild, S. M.},
  year = 2020,
  journal = {J. Phys. G: Nucl. Part. Phys.},
  volume = {47},
  number = {7},
  pages = {074001},
  publisher = {IOP Publishing},
  doi = {10.1088/1361-6471/ab8745},
  langid = {english}
}

@article{semposki2022interpolating,
  title = {Interpolating between Small- and Large-\$g\$ Expansions Using {{Bayesian}} Model Mixing},
  author = {Semposki, A. C. and Furnstahl, R. J. and Phillips, D. R.},
  year = 2022,
  journal = {Phys. Rev. C},
  volume = {106},
  number = {4},
  pages = {044002},
  publisher = {American Physical Society},
  doi = {10.1103/PhysRevC.106.044002}
}

@article{semposki2025chiral,
  title = {From Chiral Effective Field Theory to Perturbative {{QCD}}: {{A Bayesian}} Model Mixing Approach to Symmetric Nuclear Matter},
  author = {Semposki, A. C. and Drischler, C. and Furnstahl, R. J. and Melendez, J. A. and Phillips, D. R.},
  year = 2025,
  journal = {Phys. Rev. C},
  volume = {111},
  number = {3},
  pages = {035804},
  publisher = {American Physical Society},
  doi = {10.1103/PhysRevC.111.035804}
}

@article{semposki2026microscopic,
  title = {Microscopic Constraints for the Equation of State and Structure of Neutron Stars: {{A Bayesian}} Model Mixing Framework},
  author = {Semposki, A. C. and Drischler, C. and Furnstahl, R. J. and Phillips, D. R.},
  year = 2026,
  journal = {Phys. Rev. C},
  volume = {113},
  number = {1},
  pages = {015808},
  publisher = {American Physical Society},
  doi = {10.1103/fxv6-gdnw}
}

@article{sharma2025bayesian,
  title = {Bayesian Model Mixing with Multireference Energy Density Functional},
  author = {Sharma, Aman and Schunck, Nicolas and Wendt, Kyle},
  year = 2025,
  journal = {Phys. Rev. Res.},
  volume = {7},
  number = {2},
  pages = {023179},
  publisher = {American Physical Society},
  doi = {10.1103/PhysRevResearch.7.023179}
}

@article{somasundaram2025emulators,
  title = {Emulators for Scarce and Noisy Data: {{Application}} to Auxiliary Field Diffusion {{Monte Carlo}} for the Deuteron},
  author = {Somasundaram, Rahul and Armstrong, Cassandra L. and Giuliani, Pablo and Godbey, Kyle and Gandolfi, Stefano and Tews, Ingo},
  year = 2025,
  journal = {Phys. Lett. B},
  volume = {866},
  pages = {139558},
  doi = {10.1016/j.physletb.2025.139558}
}

@article{sprouse2020propagation,
  title = {Propagation of Statistical Uncertainties of {{Skyrme}} Mass Models to Simulations of R-Process Nucleosynthesis},
  author = {Sprouse, T. M. and Navarro Perez, R. and Surman, R. and Mumpower, M. R. and McLaughlin, G. C. and Schunck, N.},
  year = 2020,
  journal = {Phys. Rev. C},
  volume = {101},
  number = {5},
  pages = {055803},
  publisher = {American Physical Society},
  doi = {10.1103/PhysRevC.101.055803}
}

@article{steiner2015moving,
  title = {Moving beyond {{Chi}}-Squared in Nuclei and Neutron Stars},
  author = {Steiner, A. W.},
  year = 2015,
  journal = {J. Phys. G: Nucl. Part. Phys.},
  volume = {42},
  number = {3},
  pages = {034004},
  doi = {10.1088/0954-3899/42/3/034004},
  langid = {english}
}

@article{sun2025multiscale,
  title = {Multiscale {{Physics}} of {{Atomic Nuclei}} from {{First Principles}}},
  author = {Sun, Z. H. and Ekstr{\"o}m, A. and Forss{\'e}n, C. and Hagen, G. and Jansen, G. R. and Papenbrock, T.},
  year = 2025,
  journal = {Phys. Rev. X},
  volume = {15},
  number = {1},
  doi = {10.1103/PhysRevX.15.011028},
  langid = {english}
}

@article{svensson2022bayesian,
  title = {Bayesian Parameter Estimation in Chiral Effective Field Theory Using the {{Hamiltonian Monte Carlo}} Method},
  author = {Svensson, Isak and Ekstr{\"o}m, Andreas and Forss{\'e}n, Christian},
  year = 2022,
  journal = {Phys. Rev. C},
  volume = {105},
  number = {1},
  doi = {10.1103/PhysRevC.105.014004},
  langid = {english}
}

@article{svensson2023bayesian,
  title = {Bayesian Estimation of the Low-Energy Constants up to Fourth Order in the Nucleon-Nucleon Sector of Chiral Effective Field Theory},
  author = {Svensson, Isak and Ekstr{\"o}m, Andreas and Forss{\'e}n, Christian},
  year = 2023,
  journal = {Phys. Rev. C},
  volume = {107},
  number = {1},
  doi = {10.1103/PhysRevC.107.014001},
  langid = {english}
}

@article{terven2025comprehensive,
  title = {A Comprehensive Survey of Loss Functions and Metrics in Deep Learning},
  author = {Terven, Juan and {Cordova-Esparza}, Diana-Margarita and {Romero-Gonz{\'a}lez}, Julio-Alejandro and {Ram{\'i}rez-Pedraza}, Alfonso and {Ch{\'a}vez-Urbiola}, E. A.},
  year = 2025,
  journal = {Artif. Intell. Rev.},
  volume = {58},
  number = {7},
  pages = {195},
  doi = {10.1007/s10462-025-11198-7},
  langid = {english}
}

@article{tichai2020manybody,
  title = {Many-{{Body Perturbation Theories}} for {{Finite Nuclei}}},
  author = {Tichai, Alexander and Roth, Robert and Duguet, Thomas},
  year = 2020,
  journal = {Front. Phys.},
  volume = {8},
  publisher = {Frontiers},
  doi = {10.3389/fphy.2020.00164},
  langid = {english}
}

@article{toivanen2008error,
  title = {Error Analysis of Nuclear Mass Fits},
  author = {Toivanen, J. and Dobaczewski, J. and Kortelainen, M. and Mizuyama, K.},
  year = 2008,
  journal = {Phys. Rev. C},
  volume = {78},
  number = {3},
  pages = {034306},
  doi = {10.1103/PhysRevC.78.034306}
}

@article{utama2016nuclear,
  title = {Nuclear Charge Radii: Density Functional Theory Meets {{Bayesian}} Neural Networks},
  author = {Utama, R. and Chen, Wei-Chia and Piekarewicz, J.},
  year = 2016,
  journal = {J. Phys. G: Nucl. Part. Phys.},
  volume = {43},
  number = {11},
  pages = {114002},
  publisher = {IOP Publishing},
  doi = {10.1088/0954-3899/43/11/114002},
  langid = {english}
}

@article{utama2016nucleara,
  title = {Nuclear Mass Predictions for the Crustal Composition of Neutron Stars: {{A Bayesian}} Neural Network Approach},
  author = {Utama, R. and Piekarewicz, J. and Prosper, H. B.},
  year = 2016,
  journal = {Phys. Rev. C},
  volume = {93},
  number = {1},
  pages = {014311},
  doi = {10.1103/PhysRevC.93.014311},
  langid = {english}
}

@article{utama2017refining,
  title = {Refining Mass Formulas for Astrophysical Applications: {{A Bayesian}} Neural Network Approach},
  author = {Utama, R. and Piekarewicz, J.},
  year = 2017,
  journal = {Phys. Rev. C},
  volume = {96},
  number = {4},
  pages = {044308},
  doi = {10.1103/PhysRevC.96.044308}
}

@article{utama2018validating,
  title = {Validating Neural-Network Refinements of Nuclear Mass Models},
  author = {Utama, R. and Piekarewicz, J.},
  year = 2018,
  journal = {Phys. Rev. C},
  volume = {97},
  number = {1},
  pages = {014306},
  doi = {10.1103/PhysRevC.97.014306}
}

@article{verriere2022building,
  title = {Building Surrogate Models of Nuclear Density Functional Theory with {{Gaussian}} Processes and Autoencoders},
  author = {Verriere, Marc and Schunck, Nicolas and Kim, Irene and Marevi{\'c}, Petar and Quinlan, Kevin and Ngo, Michelle N. and Regnier, David and Lasseri, Raphael David},
  year = 2022,
  journal = {Front. Phys.},
  volume = {10},
  pages = {1},
  doi = {10.3389/fphy.2022.1028370}
}

@article{wang2019bayesian,
  title = {Bayesian {{Evaluation}} of {{Incomplete Fission Yields}}},
  author = {Wang, Zi-Ao and Pei, Junchen and Liu, Yue and Qiang, Yu},
  year = 2019,
  journal = {Phys. Rev. Lett.},
  volume = {123},
  number = {12},
  pages = {122501},
  doi = {10.1103/PhysRevLett.123.122501}
}

@article{wild2015derivativefree,
  title = {Derivative-Free Optimization for Parameter Estimation in Computational Nuclear Physics},
  author = {Wild, Stefan M. and Sarich, Jason and Schunck, Nicolas},
  year = 2015,
  journal = {J. Phys. G: Nucl. Part. Phys.},
  volume = {42},
  number = {3},
  pages = {034031},
  doi = {10.1088/0954-3899/42/3/034031},
  langid = {english}
}

@article{yang2023deepneuralnetwork,
  title = {Deep-Neural-Network Approach to Solving the Ab Initio Nuclear Structure Problem},
  author = {Yang, Y. L. and Zhao, P. W.},
  year = 2023,
  journal = {Phys. Rev. C},
  volume = {107},
  number = {3},
  pages = {034320},
  publisher = {American Physical Society},
  doi = {10.1103/PhysRevC.107.034320}
}

@article{yao2018using,
  title = {Using {{Stacking}} to {{Average Bayesian Predictive Distributions}} (with {{Discussion}})},
  author = {Yao, Yuling and Vehtari, Aki and Simpson, Daniel and Gelman, Andrew},
  year = 2018,
  journal = {Bayesian Anal.},
  volume = {13},
  number = {3},
  pages = {917},
  publisher = {International Society for Bayesian Analysis},
  doi = {10.1214/17-BA1091},
  langid = {english}
}

@article{yapa2023eigenvector,
  title = {Eigenvector Continuation for Emulating and Extrapolating Two-Body Resonances},
  author = {Yapa, Nuwan and Fossez, K{\'e}vin and K{\"o}nig, Sebastian},
  year = 2023,
  journal = {Phys. Rev. C},
  volume = {107},
  number = {6},
  pages = {064316},
  publisher = {American Physical Society},
  doi = {10.1103/PhysRevC.107.064316}
}

@article{yuksel2024nuclear,
  title = {Nuclear Mass Predictions Using Machine Learning Models},
  author = {Y{\"u}ksel, Esra and Soydaner, Derya and Bahtiyar, H{\"u}seyin},
  year = 2024,
  journal = {Phys. Rev. C},
  volume = {109},
  number = {6},
  pages = {064322},
  publisher = {American Physical Society},
  doi = {10.1103/PhysRevC.109.064322}
}

@inproceedings{zaheer2017deep,
  title = {Deep {{Sets}}},
  booktitle = {Adv. {{Neural Inf}}. {{Process}}. {{Syst}}.},
  author = {Zaheer, Manzil and Kottur, Satwik and Ravanbakhsh, Siamak and Poczos, Barnabas and Salakhutdinov, Russ R and Smola, Alexander},
  year = 2017,
  volume = {30},
  publisher = {Curran Associates, Inc.}
}

\end{document}